\documentclass[aps,prl,reprint,superscriptaddress,amsmath,amsfonts]{revtex4-2}
\usepackage{tikz}
\usepackage{graphicx}
\usepackage[hidelinks]{hyperref}

\begin{document}

\title{Supersymmetric Observables in All $\mathcal{N}=2$ Superconformal Quivers at All Couplings}

\author{Carlos Bercini}
\affiliation{Department of Mathematics, King's College London, The Strand,
London WC2R 2LS, United Kingdom}

\author{Deniz Bozkurt}
\affiliation{Institute for Theoretical Physics and Leuven Gravity Institute, KU Leuven,
Celestijnenlaan 200D, 3001 Leuven, Belgium}

\author{Shota Komatsu}
\affiliation{Abdus Salam Centre for Theoretical Physics, Blackett Laboratory,
Imperial College London, London SW7 2AZ, United Kingdom}

\author{Gabriel Lefundes}
\affiliation{IFT-UNESP, ICTP-SAIFR, Rua Dr Bento Teobaldo Ferraz 271,
01140-070 SP, Brazil}
\affiliation{Universit\'e Paris-Saclay, CNRS, CEA, Institut de Physique Th\'eorique,
91191 Gif-sur-Yvette, France}

\author{Elli Pomoni}
\affiliation{Deutsches Elektronen-Synchrotron DESY, Notkestra{\ss}e 85, 22607 Hamburg, Germany}

\begin{abstract}
We present simple and universal representations for supersymmetric observables in planar $\mathcal{N}=2$ superconformal quiver theories at finite coupling. Our result applies to arbitrary quivers and encompasses a broad class of observables, including the free energy, Wilson loops, extremal and integrated correlators. The central ingredient is a block Bessel kernel that depends on the quiver through its Cartan matrix and on the gauge couplings through effective couplings. This extends the structure known from $\mathcal{N}=4$ SYM and its orbifolds beyond the orbifold point and provides analytic handles for strong coupling. As an application, we derive new strong-coupling predictions for the $\mathbb{Z}_2$ quiver and superconformal QCD.
\end{abstract}

\maketitle

\section{Introduction}
Exact results in interacting gauge theories are invaluable, yet they are notoriously difficult to obtain. It is thus striking that,
in some planar four-dimensional supersymmetric gauge theories, a variety of finite-coupling observables can be written in terms of Fredholm determinants of Bessel kernels~\cite{Belitsky:2020qir,Beccaria:2022ypy,Korchemsky:2025eyc,Bajnok:2024epf,Bajnok:2024ymr,Bajnok:2024bqr}. In $\mathcal N=4$ SYM this structure comes from integrability: it governs the cusp anomalous dimension~\cite{Beisert:2006ez,Basso:2007wd}, the octagon form factor of four-point functions~\cite{Kostov:2019stn,Belitsky:2020qrm,Coronado:2018cxj,Coronado:2018ypq} and the logarithmic behavior of gluon amplitudes in special kinematics~\cite{Basso:2020xts,Basso:2022ruw}. The same structure reappears, from a completely different calculation, in the $\mathbb Z_M$ orbifolds of $\mathcal N=4$ SYM. These are $\mathcal N=2$ superconformal quiver theories, whose partition function on $S^4$ localizes to a matrix model~\cite{Pestun:2007rz}. In the planar limit, the one-loop determinant of this matrix model turns the free energy, the Wilson loops and the extremal correlators into Fredholm determinants of a Bessel kernel~\cite{Beccaria:2022ypy,Billo:2021rdb,Billo:2022gmq,Billo:2022lrv,Korchemsky:2025eyc,Korchemsky:2025mla,Pini:2023lyo,DeSmet:2025mbc}. At the orbifold point, where all the gauge couplings are equal, these theories also inherit the integrability of their parent~\cite{Beisert:2005he,Zoubos:2010kh}, which makes the recurrence of the kernel natural and allows the two approaches to be compared directly~\cite{Ferrando:2025qkr,lePlat:2025eod}.

An interesting question in this direction is whether the Bessel kernel structure survives away from the orbifold point, either along exactly marginal deformations or in more general $\mathcal N=2$ superconformal quiver gauge theories. These form a large class of Lagrangian theories, many of which have known holographic duals~\cite{Kachru:1998ys,Lawrence:1998ja,Gaiotto:2009gz}. For physically interesting limiting cases such as superconformal QCD, however, the search for a holographic dual remains an active area of research \cite{Gadde:2009dj,Dei:2024frl}. Beyond the orbifold point, the conventional integrable spin-chain description breaks down~\cite{Gadde:2010zi,Liendo:2011xb,Gadde:2010ku}, although recent work has uncovered dynamical symmetries beyond that framework~\cite{Pomoni:2021pbj,Bertle:2024djm,Bozkurt:2024tpz,Bozkurt:2025exl,Klabbers:2026pld,abedin2026arrowgroupoidgradedhopfalgebras}. Localization, in contrast, applies to all of them, which makes the matrix model the natural place to settle the question.

In this letter, we show that {\it all} planar $\mathcal N=2$ superconformal quiver gauge theories admit a Bessel-kernel representation, regardless of integrability. It is surprising that this structure persists away from the orbifold point, since the large-$N$ saddle point of the localized matrix integral is shifted and derivations in the literature no longer apply. Nevertheless, we find that the effects of this shift can be fully accounted for by replacing the gauge couplings with effective couplings and promoting the Bessel kernel to a block Bessel kernel that depends on the quiver through its Cartan matrix.

Our results apply to any superconformal quiver, but for illustration, we focus on two theories: the $\mathbb Z_2$ quiver away from the orbifold point~\cite{Gadde:2009dj,Gadde:2010zi,Liendo:2011xb,Gadde:2010ku,Pomoni:2011jj,Gadde:2012rv,Pomoni:2013poa,Mitev:2014yba,Mitev:2015oty,Niarchos:2019onf,Pomoni:2019oib,Niarchos:2020nxk,Pomoni:2021pbj,Galvagno:2020cgq,Galvagno:2021bbj,Gaberdiel:2022iot}, and $\mathcal N=2$ superconformal QCD (SQCD). At strong coupling, our results give analytic predictions to be matched by string theory for the $\mathbb Z_2$ quiver, and constraints on any possible string dual for SQCD.

\noindent\textbf{Summary of results.} The observables we compute in terms of block Bessel kernels at finite coupling are collected in the table below.
\begin{center}
\small
\begin{tabular}{@{}lll@{}}
\hline\hline
\multicolumn{2}{@{}l}{Observable} & Eq.\\
\hline
Free energy & $\Delta F$ & \eqref{eq:planar-free-energy}\\
Wilson loops & $\langle W\rangle$, $\langle WW\rangle$, $\langle WWW\rangle$ & \eqref{eq:wilson-mean}, \eqref{eq:wilson-correlators}, \eqref{eq:wilson-three-point}\\
Chiral primaries & $\langle\mathcal O\overline{\mathcal O}\rangle$, $\langle\mathcal O\mathcal O\overline{\mathcal O}\rangle$ & \eqref{eq:chiral-two-point}, \eqref{eq:chiral-three-point-main}\\
Mixed & $\langle W\overline{\mathcal O}\rangle$ & \eqref{eq:wilson-correlators}\\
Integrated & $\partial_m^4\log Z$, $\partial_m^2\log\langle W\rangle$ & \eqref{eq:integrated-main}, \eqref{eq:integrated-wilson-mass}\\
Bremsstrahlung & $B$ & \eqref{eq:bremsstrahlung-resolvent}\\
\hline\hline
\end{tabular}
\end{center}

\section{Setup}
\begin{figure}[ht]
\centering
\begin{tikzpicture}[every node/.style={font=\small},
  gauge/.style={circle,draw,inner sep=0pt,minimum size=13pt},
  flavor/.style={rectangle,draw,inner sep=2pt,minimum size=13pt}]
\node[gauge] (left) at (0,0) {$N$};
\node[gauge] (right) at (1.5,0) {$N$};
\draw (left) to[bend left=25] (right);
\draw (left) to[bend right=25] (right);
\node at (0.75,-0.7) {$\mathbb Z_2$ quiver};
\node[gauge] (color) at (3.5,0) {$N$};
\node[flavor] (flavor) at (5,0) {$2N$};
\draw (color) -- (flavor);
\node at (4.25,-0.7) {SQCD};
\end{tikzpicture}
\caption{Left: the $\mathbb Z_2$, or affine $\widehat A_1$, quiver, with $\mathbb{C}^{11}=\mathbb{C}^{22}=2$ and $\mathbb{C}^{12}=\mathbb{C}^{21}=-2$. Right: SQCD, with $\mathbb C=2$ and $N_{\mathrm f}=2N$. Circles represent $SU(N)$ gauge factors, links between circles represent bifundamental hypermultiplets, and squares the fundamental hypermultiplets.}
\label{fig:two-node-quiver}
\end{figure}
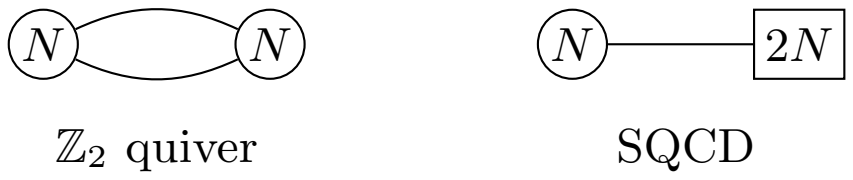

We consider $\mathcal N=2$ superconformal quiver gauge theories with gauge group $G = \prod_{I=1}^M SU(N_I)$. The quiver is specified by its Cartan matrix $\mathbb{C}$, with diagonal entries $\mathbb{C}^{II}=2$ and off-diagonal entries $\mathbb{C}^{IJ}\leq0$, where $-\mathbb{C}^{IJ}$ is the number of bifundamental hypermultiplets joining nodes $I$ and $J$. In addition, each node carries $N_{\mathrm{f},I}\geq0$ fundamental hypermultiplets and conformality requires
\begin{equation}\label{eq:quiver-balance}
\sum_{J=1}^M \mathbb{C}^{IJ}N_J=N_{\mathrm{f},I}.
\end{equation}
This balance condition restricts each connected component of the quiver to finite or affine ADE type~\cite{Nekrasov:2012xe}, and our formulas are valid for any such quiver with the two examples of $\mathbb Z_2$ quiver and SQCD shown in Figure~\ref{fig:two-node-quiver}.

We take the planar limit $N_I\to\infty$ at fixed rank ratios and fixed 't~Hooft couplings $g_I^2=g_{\mathrm{YM},I}^2N_I/(16\pi^2)$, where the instanton corrections are suppressed. In that limit, localization~\cite{Pestun:2007rz} reduces the partition function to an integral over traceless Hermitian matrices $a_I$,
\begin{equation}\label{eq:matrix-model}
Z=\int\prod_I da_I\,e^{-\sum_I\frac{N_I}{2g_I^2}\operatorname{tr}a_I^2}\,Z_{\text{1-loop}}(a),
\end{equation}
with the one-loop determinant explicitly written in the Supplemental Material. When the couplings are all equal, the matrix model can be cast in terms of the kernel
\begin{equation}\label{eq:bessel-kernel-simple}
\begin{aligned}
K_{nm}(g,\tilde g)
 =&\cos\!\frac{\pi(n-m)}{2} \frac{\sqrt{nm}}{2}\times \\
 &\times \int_0^\infty\frac{dt}{t}
 J_n(2 g t)\chi(t)J_m(2 \tilde g t),
\end{aligned}
\end{equation}
where $J_n$ is the Bessel function of the first kind, $n,m\geq2$, and $\chi(t)=-1/\sinh^2(t/2)$ is the symbol.

\vspace{0.5em}
\noindent\textbf{Effective couplings.} Away from the orbifold point, the one-loop determinant
shifts the saddle point of the matrix model at large $N$. Remarkably, we found that the Gaussian structure can be recovered by
introducing a set of \textit{effective couplings}
$h_I\equiv h_I(g_1,\ldots,g_M)$, an idea originally proposed in \cite{Pomoni:2013poa,Mitev:2014yba,Mitev:2015oty}.
As we show in the Supplemental Material, in suitable modes
$y^I_n$ adapted to the effective couplings the planar
partition function becomes exactly Gaussian,
\begin{equation}\label{eq:gaussian-effective}
Z\propto\int dy\,
\exp\left[-\frac12y^{\mathsf T}
(1-\mathbb K)y+\mathsf y^{\mathsf T}y\right],
\end{equation}
where $y$ collects the modes $y^I_n$, with $n\geq2$,
of the eigenvalue densities on the intervals $[-2h_I,2h_I]$,
and the source $\mathsf y$ is given below. The Gaussian integral is controlled by the block Bessel kernel
\begin{equation}\label{eq:bessel-kernel}
\begin{aligned}
\mathbb{K}^{IJ}_{nm} =\mathbb C^{IJ} K_{nm}(h_I,h_J)\,,
\end{aligned}
\end{equation}
where $\mathbb{C}$ is the Cartan matrix of the quiver and the kernel $K_{nm}$ depends on the two different couplings as~\eqref{eq:bessel-kernel-simple}. Because the exponent in~\eqref{eq:gaussian-effective} is quadratic, the saddle is given by $y_\star=(1-\mathbb K)^{-1}\mathsf y$, and all the nonlinearity of the problem is moved to the $M$ effective couplings $h_I$, which enter both $\mathbb K$ and $\mathsf y$.

In the decoupled Gaussian model, i.e.\ the partition function~\eqref{eq:matrix-model} without the $Z_{\text{1-loop}}$ factor, the density at node $I$ is the Wigner semicircle $\rho_I\propto\sqrt{4g_I^2-x^2}$, supported on $[-2g_I,2g_I]$. The one-loop determinant deforms the densities, whose support is now controlled by the effective couplings $[-2h_I,2h_I]$. Requiring the eigenvalue densities to vanish at the endpoints fixes the $h_I$ through a set of coupled equations,
\begin{equation}\label{eq:effective-couplings}
\frac{h_I^2}{g_I^2}=1+\frac{1}{N_I}\,\mathsf x_I^{\mathsf T}\,\frac{\mathbb K}{1-\mathbb K}\,\mathsf y,
\end{equation}
where $\mathsf x_I$ and $\mathsf y$ are the following vectors
\begin{align}
(\mathsf x_I)^J_n&=\delta^{IJ}\sqrt n,\\
\mathsf y^I_n&=-\frac{2N_I}{\sqrt n}\left(\cos\frac{\pi n}{2}+\frac{h_I^2}{2g_I^2}\,\delta_{n,2}\right).
\end{align}
In deriving~\eqref{eq:effective-couplings}, we assumed
that each eigenvalue density remains supported on a
single interval. This holds at weak coupling and is
consistent with the known strong-coupling solutions
of SQCD and the $\mathbb Z_2$ quiver
~\cite{Passerini:2011fe,Zarembo:2020tpf}. Among the solutions of~\eqref{eq:effective-couplings},
we select the branch continuously connected to the
Gaussian saddle, $h_I\to g_I$ at weak coupling. For example, in circular quivers, one can expand~\eqref{eq:effective-couplings} at weak and strong coupling, with fixed ratios of the couplings, and obtain \footnote{It is also possible to write the strong coupling expressions for finite linear quivers. We leave these expressions and their geometric interpretation for future work.}
\begin{equation}\label{eq:h-expansions}
h_I=\left\{
\begin{aligned}
&g_I-3\zeta(3)\,g_I^3\sum_{J=1}^M\mathbb C^{IJ}\frac{N_J}{N_I}\,g_J^2+O(g^7),\\[6pt]
&\frac{\sqrt\lambda}{4\pi}-\frac{1}{2\pi}\sum_{k=0}^{\!M-1\!}\log\frac{\sin(\varphi_I+\theta^{(I)}_k)}{\sin(\varphi^{\text{o}}_I+\theta^{\text{o}}_k)}+O(\lambda^{-\frac12}).
\end{aligned}\right.
\end{equation}
At strong coupling the couplings $\lambda_I=16\pi^2g_I^2$ appear in the following combinations,
\begin{equation}\label{eq:strong-angles}
\lambda^{-1}=\frac{\sum_J\lambda_J^{-1}}{M}\,,\quad
\theta^{(I)}=\frac{\pi\lambda}{M\lambda_I}\,,\quad
\theta^{(I)}_k=\sum_{j=1}^{k}\theta^{(I-j)}\,,
\end{equation}
so that $\sum_I\theta^{(I)}=\pi$. The auxiliary angle $\varphi_I$ is fixed by
\begin{equation}\label{eq:strong-phi}
\sum_{k=0}^{M-1}\cot(\varphi_I+\theta^{(I)}_k)=0\,,\qquad 0<\varphi_I<\theta^{(I)}\,,
\end{equation}
which has a unique solution: the value of $\varphi_I$ that minimizes $h_I$. The superscript $\text{o}$ in~\eqref{eq:h-expansions} denotes the values at the orbifold point when the couplings are the same $\lambda_I=\lambda$, namely $\theta^{\text{o}}_k=k\pi/M$ and $\varphi^{\text{o}}_I=\pi/(2M)$.

Since~\eqref{eq:matrix-model} reduces to a Gaussian integral controlled by~\eqref{eq:bessel-kernel}, it can be evaluated in closed form once the $h_I$ are known. More precisely, we consider the difference between the free energy of the quiver and that of the decoupled Gaussian model,
\begin{equation}\label{eq:free-energy-definition}
\Delta F=-\log\frac{Z}{\prod_I Z_{{\rm G},I}(g_I)},
\end{equation}
which at planar order is given by
\begin{align}
\Delta F&=-\sum_{I=1}^M N_I^2\left[\log\frac{h_I}{g_I}
+\frac14\left(\frac{h_I^2}{g_I^2}-1\right)
         \left(\frac{h_I^2}{g_I^2}-3\right)\right]\nonumber\\
&\quad-\frac12\,\mathsf y^{\mathsf T}\,\frac{\mathbb K}{1-\mathbb K}\,\mathsf y.\label{eq:planar-free-energy}
\end{align}
The first line depends only on the ratios $h_I/g_I$, while the second resums the one-loop interactions. For affine quivers at equal couplings one has
\begin{equation}\label{afinneEqualRelation}
  h_I=g_I \quad \text{and} \quad \mathbb K\mathsf y=0\,,
\end{equation}
and $\Delta F$ vanishes at planar order, as required by planar equivalence with $\mathcal N=4$ SYM.

\section{Observables}

Both Wilson loops and single-trace
chiral operators are linear in the modes $y$
of~\eqref{eq:gaussian-effective}. Their insertion leaves the kernel
unchanged and shifts the source,
$\mathsf y\to\mathsf y+t\,\mathsf u$, by a vector $\mathsf u$ characteristic to the
insertion: $\mathsf w_I$ for the Wilson loop and $\mathsf z_L^I$
for the chiral primary.

\vspace{0.5em}
\noindent\textbf{Wilson loop.} The circular Wilson loop at node $I$, generalized to include a weight $\alpha$~\cite{Griguolo:2024ygt}, is represented in the matrix model by the insertion
\begin{equation}\label{eq:wilson-loop-definition}
W_I(\alpha)=\frac{1}{N_I}\operatorname{tr}e^{2\pi\alpha a_I},
\qquad W_I=W_I(1).
\end{equation}
Its expectation value at $\alpha=1$ gives the regular circular Wilson loop, and its derivative at $\alpha=1$ gives the Bremsstrahlung function~\cite{Fiol:2015spa,Fiol:2015mrp,Gomez:2018usu,Bianchi:2019dlw}, which we compute in the Supplemental Material. Its planar expectation value is
\begin{equation}\label{eq:wilson-mean}
\begin{aligned}
\langle W_I(\alpha)\rangle=&I_0(4\pi\alpha h_I)-\frac{h_I^2}{g_I^2}I_2(4\pi\alpha h_I)\\
&+\mathsf w_I(\alpha)^{\mathsf T}\frac{\mathbb K}{1-\mathbb K}\,\mathsf y,
\end{aligned}
\end{equation}
where $I_n$ is the modified Bessel function of the first kind, and $\mathsf w_I$ is the vector
\begin{equation}\label{eq:wilson-vector}
\bigl(\mathsf w_I(\alpha)\bigr)^J_n=\frac{\delta^{IJ}}{N_I}\sqrt n\,I_n(4\pi\alpha h_I),
\qquad \mathsf w_I=\mathsf w_I(1).
\end{equation}
For affine quivers at equal couplings~\eqref{afinneEqualRelation}, the last term of~\eqref{eq:wilson-mean} vanishes and, since $I_0(x)-I_2(x)=2I_1(x)/x$, the first two reproduce the $\mathcal N=4$ SYM result~\cite{Erickson:2000af,Drukker:2000rr}.

The effective couplings can also be read off from the Wilson loop itself. At large $\alpha$, $\langle W_I(\alpha)\rangle$ is dominated by the eigenvalues at the edge of the support $2h_I$, so that
\begin{equation}\label{eq:h-from-wilson}
h_I=\lim_{\alpha\to\infty}\frac{\log\langle W_I(\alpha)\rangle}{4\pi\alpha}.
\end{equation}
This suggests a curious physical interpretation of the effective
couplings in terms of the exponential growth of the Wilson loops.
A similar effective coupling was defined in~\cite{Mitev:2014yba} by matching the Wilson loop to the $\mathcal N=4$ SYM result. It is, however, a different quantity: it depends on the whole eigenvalue density, while $h_I$ only depends on its edge, and the two differ beyond the leading weak-coupling correction.

\vspace{0.5em}
\noindent\textbf{Two-point functions.} On $S^4$, the single-trace chiral primary $\mathcal O_L^I$ of
length $L$ at node $I$ mixes with lower-dimensional operators,
requiring Gram--Schmidt orthogonalization of $\operatorname{tr}a_I^L$
against all lower-dimensional operators at every node in the matrix
model~\cite{Gerchkovitz:2016gxx,Rodriguez-Gomez:2016cem,Billo:2022fnb}.
Like the Wilson loop, it has an associated vector
\begin{equation}\label{eq:chiral-mode-vector}
(\mathsf z_{L}^I)^J_n=\delta^{IJ}\delta_{nL}\sqrt L\,h_I^L.
\end{equation}
Let $\mathbb K_L$ denote the restriction of~\eqref{eq:bessel-kernel} to $n,m\geq L$. The two-point functions of chiral operators can be written as \footnote{For fixed $L$, the operators at different nodes mix, and~\eqref{eq:chiral-two-point} defines an $M\times M$ matrix of two-point functions, with $I,J$ running over all the nodes of the quiver. Its determinant is a simple ratio of Fredholm determinants,
\begin{equation}\label{eq:chiral-two-point-determinant}
\det_{1 \leq I,J \leq M}\langle\mathcal O_L^I\overline{\mathcal O}_L^J\rangle
= \left(\prod_{I=1}^M L\,h_I^{2L}\right)
\frac{\det(1-\mathbb K_{L+1})}{\det(1-\mathbb K_L)}.
\end{equation}}
\begin{equation}\label{eq:chiral-two-point}
\langle\mathcal O_L^I\overline{\mathcal O}_L^J\rangle
={\mathsf z_{L}^I}^{\mathsf T}(1-\mathbb K_L)^{-1}\mathsf z_{L}^J.
\end{equation}
The same vectors, $\mathsf w_I$ of~\eqref{eq:wilson-vector} and $\mathsf z_L^I$ of~\eqref{eq:chiral-mode-vector}, can also be used to construct the connected two-point function of two circular Wilson loops and the mixed two-point function of a Wilson loop and a chiral operator,
\begin{equation}\label{eq:wilson-correlators}
  \begin{aligned}
  \langle W_I W_J\rangle_c &=\mathsf w_I^{\mathsf T}(1-\mathbb K)^{-1}\mathsf w_J, \\
  \langle W_I \overline{\mathcal O}_L^J\rangle_c &=\mathsf w_I^{\mathsf T}(1-\mathbb K_L)^{-1}\mathsf z_L^J,
  \end{aligned}
\end{equation}
where the subscript $c$ denotes the connected part of the correlator, $\langle AB\rangle_c=\langle AB\rangle-\langle A\rangle\langle B\rangle$.

\vspace{0.5em}
\noindent\textbf{Extremal three-point functions.} Using the same vectors and defining the legs
\begin{equation}\label{eq:chiral-leg}
\Lambda_L^{IA}=\mathsf x_A^{\mathsf T}\,(1-\mathbb K_L)^{-1}\,\mathsf z_L^I ,
\end{equation}
we compute the three-point functions,
\begin{equation}\label{eq:chiral-three-point-main}
\langle\mathcal O_{L_1}^{I}\mathcal O_{L_2}^{J}\overline{\mathcal O}_{L_3}^{K}\rangle
=\sum_{A=1}^M\frac{\Lambda_{L_1}^{IA}\,\Lambda_{L_2}^{JA}\,\Lambda_{L_3}^{KA}}{\Delta_A},
\end{equation}
valid for extremal correlators, $L_3=L_1+L_2$, which are the only non-vanishing ones. The denominator is
\begin{equation}\label{eq:edge-stiffness}
\Delta_A=N_A\frac{h_A^2}{g_A^2}-\frac14\,{\mathsf x'_A}^{\mathsf T}\frac{\mathbb K}{1-\mathbb K}\,\mathsf y,
\qquad
(\mathsf x'_A)^J_n=\delta^{AJ}n^{5/2},
\end{equation}
and for affine quivers at equal couplings~\eqref{afinneEqualRelation} it reduces to $\Delta_A=N_A$. The three-point functions of Wilson loops have the same structure, and we give them in~\eqref{eq:wilson-three-point} of the Supplemental Material.

\vspace{0.5em}
\noindent\textbf{Integrated correlators.} At nodes with fundamental
hypermultiplets we can also turn on masses. Giving mass $+m_I$ to half
of the $N_{\mathrm f,I}$ fundamentals of node $I$ and $-m_I$ to the other
half, so that the mass matrix is traceless, leaves the kernel unchanged
and shifts the source in~\eqref{eq:gaussian-effective}. The shift is
controlled by Wilson-loop vectors~\eqref{eq:wilson-vector} of imaginary
weight,
\begin{equation}\label{eq:mass-vector-main}
\omega_{Ik}=\frac12\int_0^\infty\!dt\,t^k\chi(t)\sum_{\sigma=\pm1}
\mathsf w_I\Big(\frac{i\sigma t}{2\pi}\Big).
\end{equation}
Four mass derivatives of $\log Z$ give the integrated four-point
functions of flavor moment maps~\cite{Chester:2022sqb}, the
dimension-two superconformal primaries of the flavor-current multiplets.
Unlike the chiral correlators above, they also receive contributions from unprotected operators.
At planar order we find
\begin{equation}\label{eq:integrated-main}
\begin{aligned}
&\partial_{m_I}^2\partial_{m_J}^2\log Z\big|_{m=0}\\
&\;=\delta^{IJ}N_{\mathrm f,I}N_I\Big[12\zeta(3)
-\frac12\,\mathsf y^{\mathsf T}(1-\mathbb K)^{-1}\omega_{I3}\Big]\\
&\;\;+\frac{1+2\delta^{IJ}}{4}N_{\mathrm f,I}N_{\mathrm f,J}N_IN_J\,
\omega_{I1}^{\mathsf T}(1-\mathbb K)^{-1}\omega_{J1}.
\end{aligned}
\end{equation}
This holds for any balanced quiver, and is non-trivial only for finite
ones, since affine quivers have no fundamental hypermultiplets. In the same way, two mass derivatives of $\log\langle W_I\rangle$ give the integrated correlators in the presence of a Wilson line, see~\eqref{eq:integrated-wilson-mass} in the Supplemental Material.

All the formulas in this section reproduce the known perturbative results at weak coupling~\cite{Fiol:2020bhf,Billo:2019fbi,Billo:2018oog,Rodriguez-Gomez:2016ijh,Pini:2017ouj,Fiol:2021icm,Fiol:2022vvv,Preti:2022inu,lePlat:2026bvt,lePlat:2026ndd}, the Wilson loops of~\cite{Zarembo:2020tpf,Ouyang:2020hwd,Passerini:2011fe} at strong coupling, and the finite-coupling formulas of the orbifold theories at equal couplings. We have also compared them with direct numerical solutions of the saddle-point equations for the $\mathbb Z_2$ quiver and for SQCD at intermediate couplings. We now study the two cases of Figure~\ref{fig:two-node-quiver} in detail: the $\mathbb Z_2$ quiver and $\mathcal N=2$ SQCD.

\section{Strong coupling: $\mathbb Z_2$ quiver}
To study the strong coupling of the quiver theory, we take both couplings large with fixed ratio~\cite{Zarembo:2020tpf}. Restricting~\eqref{eq:h-expansions} to the $M=2$ case gives the effective couplings
\begin{equation}
    h_{1,2}=\frac{\sqrt\lambda}{4\pi}-\frac{1}{2\pi}\log(1\pm\cos\theta)+O(\lambda^{-\frac12}),
\end{equation}
since~\eqref{eq:strong-phi} gives $\varphi_I=\theta^{(I)}/2$ and the two terms of the sum coincide. Here $\theta\equiv\pi\lambda/(2\lambda_2)$ is the angle~\eqref{eq:strong-angles} of the second node, and that of the first node is $\pi-\theta$.
In the rest of this section we neglect corrections of order $\lambda^{-3/2}$ and provide the strong coupling expansions for the Wilson loop expectation value and the two- and three-point functions of chiral primaries.

\vspace{0.5em}
\noindent\textbf{Two-point functions.} To make contact with holography, we want to consider an orthogonal basis of operators. We define the \textit{twisted} and \textit{untwisted} operators as
\begin{equation}\label{chiralPrimaryNorm}
T_L=\frac{\mathcal O_L^1-\mathcal O_L^2}{L\sqrt{L-1}},\quad U_L=\left(1-\frac{\theta_L}{\pi}\right)\frac{\mathcal O_L^1}{\sqrt{L}}+\frac{\theta_L}{\pi}\frac{\mathcal O_L^2}{\sqrt{L}}.
\end{equation}
By demanding orthogonality, we fix $\theta_L$ at strong coupling to be
\begin{equation}\label{thetaLDef}
    \theta_L=\theta-\frac{2(L-1)\mathrm{Cl}_2(2\theta)}{\sqrt\lambda}\Big(1-\frac{2L\,\mathrm{Cl}_1(2\theta)}{\sqrt\lambda}\Big)\,.
\end{equation}
The $\mathrm{Cl}_n$ are the Clausen functions: $\mathrm{Cl}_n(x)=\mathrm{Re}\,\mathrm{Li}_n(e^{ix})$ for odd $n$ and $\mathrm{Cl}_n(x)=\mathrm{Im}\,\mathrm{Li}_n(e^{ix})$ for even $n$. For simplicity we also define the twisted/untwisted quantities
\begin{equation}
  \{d_X(L),\lambda_X\} = \begin{cases}
  \{L,\lambda\}, & X = U \\
  \{L-1,\lambda^\prime\}, & X = T \\
  \end{cases}.
\end{equation}
The two-point functions of $U_L$ and $T_L$ are
\begin{equation}
  \langle X_L \overline{X}_L \rangle = \frac{1}{2}\Big(\frac{\lambda_X}{16\pi^2}\Big)^{d_X(L)},
\end{equation}
with the twisted coupling given by
\begin{align}\label{twistedCouplingDef}
  \sqrt{\lambda'}=\sqrt{\lambda}-4\log2+4\log\cosh\!\big(\pi(h_1-h_2)\big).
\end{align}
Equivalently, $\sqrt{\lambda'}=\sqrt\lambda-4\log(2\sin\theta')$, with $\theta'$ being the angle defined by the effective couplings, $\tan(\theta'/2)=e^{\pi(h_1-h_2)}$, which coincides with $\theta_{1/2}$, the value of~\eqref{thetaLDef} at $L=\frac12$, up to corrections of order $\lambda^{-3/2}$.
When the couplings are equal,
$\sqrt{\lambda'}=\sqrt{\lambda}-4\log 2$ as in~\cite{Beccaria:2022ypy}. For general values of the couplings, the ratio of two-point functions takes the same form as in~\cite{Beccaria:2022ypy} and reads
\begin{equation}
\frac{\langle T_L\overline{T}_L\rangle}{\langle U_L\overline{U}_L\rangle}=\frac{16\pi^2}{\lambda}\Big(\frac{\lambda'}{\lambda}\Big)^{L-1}.
\end{equation}

\vspace{0.5em}
\noindent\textbf{Extremal three-point functions.}
For operators $X,Y,Z\in\{U,T\}$ of lengths $k$, $\ell$ and $p=k+\ell$, we define the normalized three-point functions
\begin{equation}\label{eq:C-normalization}
\begin{aligned}
C_{XY\bar Z}&\equiv\frac{N\,\langle X_kY_\ell\overline{Z}_p\rangle}{\sqrt{\langle X_k\overline{X}_k\rangle\langle Y_\ell\overline{Y}_\ell\rangle\langle Z_p\overline{Z}_p\rangle}}\\[4pt]
&=\sqrt{\frac{d_X(k)d_Y(\ell)d_Z(p)}{2}}\,
\Big(\frac{\lambda}{\lambda'}\Big)^{n_T/4}\mathcal{C}_{XY\bar Z}\,,
\end{aligned}
\end{equation}
where $n_T$ is the number of twisted operators and $\mathcal{C}_{XY\bar Z}$ is the reduced structure constant:
\begin{align}
\mathcal{C}_{UU\bar U}&= 1,\\
\mathcal{C}_{UT\bar U}&=\frac{4\mathrm{Cl}_2(2\theta)}{\lambda}(k+1)(p-1),\\
\mathcal{C}_{UT\bar T}&= 1-\frac{4\mathrm{Cl}_2(2\theta)}{\lambda}(k^2-1)\cot\theta,\\
\mathcal{C}_{TT\bar T}&=-2\cot\theta'\Big[1+\frac{\mathrm{Cl}_2(2\theta)}{\lambda}(3\cot\theta+D\tan\theta)\Big],
\end{align}
where $D=\sum_{L=k,\ell,p}d_T(L)^2$, with all the other combinations taking a similar form~\footnote{Correlators with an odd number of twisted operators vanish at the orbifold point, $\theta=\pi/2$, as required by the
$\mathbb Z_2$ symmetry: with a single twisted operator they
start at order $\lambda^{-1}$ and are proportional to
$\mathrm{Cl}_2(2\theta)$, while the purely twisted one is of
order one and proportional to $\cot\theta'$. With two
twisted operators, the leading term is the untwisted one with
$L\to L-1$ for each twisted leg, dressed by
$(\lambda/\lambda')^{1/2}$.}.

\vspace{0.5em}
\noindent\textbf{Wilson loops.} The Wilson loop expectation value is controlled by an angle $\theta_W$ whose expansion is
\begin{equation}
\theta_W=\theta+\frac{\mathrm{Cl}_2(2\theta)}{\sqrt\lambda}+\frac{\mathrm{Cl}_2(2\theta)}{\lambda}\Big(\frac34-\mathrm{Cl}_1(2\theta)\Big)\,.
\end{equation}
The ratio of each Wilson loop to the $\mathcal N=4$ SYM counterpart is a node-dependent function $w_I(\theta_W)$, found at leading order in~\cite{Zarembo:2020tpf,Ouyang:2020hwd}, times a universal factor. As for the chiral primaries, we define twisted and untwisted combinations of Wilson loops
\begin{equation}
    W_T = W_1 - W_2\,, \quad W_U = \Big(1-\frac{\theta_W}{\pi}\Big)W_1 + \frac{\theta_W}{\pi}W_2\,.
\end{equation}
The ratios are
\begin{equation}
\frac{\langle W_{U,T}\rangle(\lambda_1,\lambda_2)}{\langle W_{\mathcal N=4}\rangle(\lambda)}= w_{U,T}(\theta_W)\,e^{3[\mathrm{Cl}_3(2\theta)-\mathrm{Cl}_3(\pi)]/\lambda},
\end{equation}
where $\langle W_{\mathcal N=4}\rangle(\lambda)=2I_1(\sqrt\lambda)/\sqrt\lambda$ is the $\mathcal N=4$ Wilson loop expectation value. The functions $w_U$ and $w_T$ are periodic in $\theta$ and take the very simple form
\begin{equation}
  \label{eq:wUwT}
    w_U(\theta) = \frac{1}{\sin^2\theta},\;\;
    w_T(\theta) = -\pi\frac{\cos\theta}{\sin^3\theta} = \frac{\pi}{2} \partial_\theta w_U(\theta)\,.
\end{equation}
When the couplings are equal, $\theta_W=\frac{\pi}{2}$,
$w_U=1$ and $w_T=0$, recovering the $\mathcal N=4$
SYM result at each node.

\vspace{0.5em}

\noindent\textbf{String theory.} The dual picture is type IIB string theory on AdS$_5\times\mathrm S^5/\mathbb Z_2$~\cite{Kachru:1998ys,Lawrence:1998ja}, with tension $T = \frac{\sqrt{\lambda}}{2\pi}$ and period $\theta=\frac{1}{4\pi\alpha'}\int_\Sigma B$ of the $B$-field through the collapsed cycle $\Sigma$. Because $\Sigma$ has zero area, we have to take into account contributions from worldsheet instantons wrapping it, which, unlike those wrapping finite-area cycles~\cite{BarredoMartinez:2026ksr}, are not suppressed. In \cite{Zarembo:2020tpf}, it was argued that the combination $w_{+} = (w_1 + w_2)/2$ should be computed from a ratio of partition functions of such instantons. Remarkably, considering instead $w_U$, defined above, we are able to realize this idea. Namely, the untwisted ratio is simply given by
\begin{align}
  \label{eq:wU-instantons}
    w_U = \lim_{\epsilon \rightarrow 0}
    \frac{Z_{\epsilon,\theta}}{Z_{\epsilon,\frac{\pi}{2}}}
    = \lim_{\epsilon \rightarrow 0}
    \frac{\sum_k e^{-\epsilon |k|} e^{2 ik\theta}}
    {\sum_k e^{-\epsilon |k|}(-1)^k}
    = \frac{1}{\sin^2\theta}\,.
\end{align}
Using \eqref{eq:wUwT}, its twisted counterpart is given by the derivative of $w_U$. Beyond the prefactors $w_U$ and $w_T$, our results predict the subleading corrections to correlation functions and Wilson loops which should also have an interpretation in the string dual. In fact, they look like instanton sums as well: the Clausen functions $\mathrm{Cl}_n(2\theta)$ are the real or imaginary parts of $\sum_{k\geq1}e^{2ik\theta}/k^n$, which has the same phases as~\eqref{eq:wU-instantons}, with the instanton number $k$ now weighted by $k^{-n}$.

\section{Strong coupling: $\mathcal N = 2$ SQCD}

When the coupling $g_2$ of the second node is sent to zero, the $\mathbb Z_2$ quiver studied above reduces to $SU(N)$ SQCD with $N_{\mathrm f}=2N$ fundamental hypermultiplets, together with a decoupled free vector multiplet~\cite{Gadde:2009dj,Gadde:2010zi}. In this regime, the 't Hooft limit of the quiver theory becomes a Veneziano limit of SQCD, where both $N$ and $N_{\mathrm f}$ are taken to be large with their ratio kept fixed. 

In SQCD, the effective coupling $h$ of the single node grows only logarithmically with the bare coupling $\lambda_1$~\cite{Passerini:2011fe} (see also~\cite{Bourgine:2011ie,Russo:2012ay}), rather than like $\sqrt{\lambda_1}$ as in the $\mathbb Z_2$ quiver. Solving~\eqref{eq:effective-couplings} at strong coupling as in~\cite{Zarembo:2020tpf}, we find with $\sqrt\lambda\equiv4\pi h$ that
\begin{equation}\label{eq:sqcd-coupling}
\lambda_1\simeq\frac{8\pi^2}{\Gamma(1/4)^2}\,\lambda^{1/4}e^{\sqrt\lambda/4}\Big(1+\frac{1-6\log2}{2\sqrt\lambda}\Big).
\end{equation}
The harmonic mean of the bare couplings vanishes in this limit. The coupling $\lambda$ plays the role it had in the $\mathbb Z_2$ quiver and the Wilson loop and the chiral correlators are expanded in $1/\sqrt\lambda$. More generally, any node of a quiver that is much more strongly coupled than its neighbors behaves as SQCD at a rescaled coupling, as we show in the Supplemental Material.

\vspace{0.5em}
\noindent\textbf{Two-point functions.}
Normalizing the chiral primaries of SQCD as the twisted operators~\eqref{chiralPrimaryNorm} of the $\mathbb Z_2$ quiver, $T_L=\mathcal O_L/(L\sqrt{L-1})$, gives
\begin{equation}\label{eq:sqcd-two-point}
\begin{aligned}
&\langle T_L\overline{T}_L\rangle\simeq\frac12\Big(\frac{\lambda'}{16\pi^2}\Big)^{L-1}\\
&\quad\times\Big[1+\frac{9\zeta(3)(L-1)(2L-1)(2L-3)}{2\lambda'^{3/2}}\Big],
\end{aligned}
\end{equation}
where the twisted coupling is $\sqrt{\lambda'}=\sqrt\lambda-6\log2$, which is the $\theta\to\pi$ limit of the twisted coupling appearing in the $\mathbb Z_2$ quiver~\eqref{twistedCouplingDef}, written in terms of the effective coupling $h_1$ of the surviving node. At leading order, this matches the scaling found in~\cite{Baggio:2016skg}. As for the twisted operators of the $\mathbb Z_2$ quiver, there is no correction of order $\lambda'^{-1}$ and the first one appears at order $\lambda'^{-3/2}$.

\vspace{0.5em}
\noindent\textbf{Extremal three-point functions.}
For a single node, the sum in~\eqref{eq:chiral-three-point-main} reduces to a single term, and since all chiral primaries are of the twisted type, the only structure constant is $C_{TT\bar T}$. Normalizing it as in~\eqref{eq:C-normalization}, with $n_T=3$ and $d_T(L)=L-1$, we find at strong coupling
\begin{equation}\label{eq:sqcd-CTTT}
\mathcal C_{TT\bar T}\simeq\frac{32\pi}{\Gamma(1/4)^2}\,\frac{e^{\sqrt\lambda/4}}{\lambda^{3/4}}\Big(1-\frac{3}{2\sqrt\lambda}\Big).
\end{equation}
At leading order this gives $\mathcal C_{TT\bar T}\simeq4\lambda_1/(\pi\lambda)$, which matches the growth found in~\cite{Baggio:2016skg} for $k=\ell=2$ and extends the three-point functions to all lengths.

\vspace{0.5em}
\noindent\textbf{Wilson loops.}
As in the $\mathbb Z_2$ quiver, we compare the circular Wilson loop to its $\mathcal N=4$ SYM counterpart
\begin{equation}\label{eq:sqcd-wilson-ratio}
\frac{\langle W\rangle}{\langle W_{\mathcal N=4}\rangle(\lambda)}\simeq\frac{\pi^2}{8}\,\frac{\lambda}{\lambda_1}\Big(1+\frac{2-3\log2}{\sqrt\lambda}\Big).
\end{equation}
The overall factor $\lambda/\lambda_1\sim e^{-\sqrt\lambda/4}$ reduces the exponential growth of the Wilson loop expectation value to
$e^{\frac34\sqrt\lambda}$, and the ratio fixes in closed form the prefactor estimated numerically
in~\cite{Passerini:2011fe}. Since the factor $\lambda/\lambda_1$ does not depend on the weight $\alpha$ in~\eqref{eq:wilson-loop-definition}, it cancels in the Bremsstrahlung function, which is that of $\mathcal N=4$ SYM at coupling $\lambda$ up to a small constant, see the Supplemental Material.

\vspace{0.5em}
\noindent\textbf{Integrated correlators.}
For the single node of SQCD, with masses $\pm m$ for the two halves of
the $2N$ fundamentals, the integrated four-point function of flavor
moment maps~\eqref{eq:integrated-main} becomes at strong coupling
\begin{equation}\label{eq:sqcd-integrated}
\partial_m^4\log Z\big|_{m=0}\simeq96N^2\big[\zeta(3)-\beta(4)\big],
\end{equation}
where $\beta(s)=\sum_{k\geq0}(-1)^k(2k+1)^{-s}$ is the Dirichlet beta
function, and one quarter of the result comes from the first line of~\eqref{eq:integrated-main}, which for a general mass matrix $\mathbf M$ multiplies the single trace $\operatorname{tr}\mathbf M^4$. This agrees with the free energy of the massive theory at infinite coupling~\cite{Russo:2013kea}, and extends the weak-coupling results of~\cite{Fiol:2023cml}. Unlike the Wilson loop and the chiral correlators, which are
controlled by the edge of the eigenvalue density, this quantity is
controlled by its bulk, which approaches a fixed profile~\cite{Passerini:2011fe,Russo:2013kea}. It therefore remains finite at strong coupling,
and its corrections are exponentially small, of order
$e^{-\sqrt\lambda/2}$, rather than powers of $1/\sqrt\lambda$.

\vspace{0.5em}
\noindent\textbf{String theory.}
SQCD corresponds to the singular limit,
where the $B$-field holonomy becomes trivial and no
supergravity regime is expected~\cite{Gadde:2009dj}.
Nevertheless, the Wilson loop and chiral correlators
exhibit a common logarithmically growing scale.
Interpreting $\log\langle W\rangle\simeq2\pi T_W$ as
the regularized action of a fundamental string ending
on the circle gives the tension seen by the Wilson loop \footnote{This is not the only possible definition: the Bremsstrahlung function, which probes the fluctuations of the string, gives instead $4\pi^2B\simeq\sqrt\lambda$, that is the full tension $\sqrt\lambda/2\pi$ of $\mathcal N=4$ SYM at coupling $\lambda$ (see the Supplemental Material).},
\begin{equation}
T_W\simeq\frac34\,\frac{\sqrt\lambda}{2\pi}\simeq\frac{3}{2\pi}\log\lambda_1.
\end{equation}
The inverse tension thus decreases only logarithmically in $\lambda_1$.
The missing $\sqrt\lambda/4$ in the exponent does not depend on the weight $\alpha$, so it can also be attributed to the string coupling: as in $\mathcal N=4$ SYM, $N\langle W\rangle\propto\lambda^{1/4}e^{\sqrt\lambda}/g_s$ with $g_s=\lambda_1/(4\pi N)$.
The normalized three-point functions, in turn, are $C/N\propto(\lambda_1/\lambda)/N\propto g_s/\lambda$. This is the same form as in $\mathcal N=4$ SYM, but $\lambda_1$ is exponentially larger than $\lambda$. Both expansions remain
parametrically controlled 
for $1\ll\sqrt\lambda$ and $\lambda_1\ll N$, where $g_s$ is small and instantons are suppressed.
A possible geometric origin of this common scale is a
throat whose length grows logarithmically with the
coupling, as in the linear-dilaton backgrounds near
singularities~\cite{Giveon:1999zm,Giveon:1999px} and
the non-critical string theories proposed as duals of
SQCD~\cite{Pelc:2000hx,Gadde:2009dj,Dei:2024frl}.
The integrated correlator~\eqref{eq:sqcd-integrated} gives another constraint. In a weakly curved string dual, a growing tension would make all the massive open strings heavy, and the single-trace part of~\eqref{eq:sqcd-integrated} would vanish. Here it remains finite, so some of the mesons made of a quark and an antiquark keep dimensions of order one at arbitrarily strong coupling. They can be single open strings, or states of several light mesons exchanged through loops of open strings, which are not suppressed for $N_{\mathrm f}=2N$ (see the Supplemental Material).
\vspace{0.5em}

\section{Outlook}
Our results provide, for the first time, exact expressions at finite coupling for supersymmetric observables in planar $\mathcal{N}=2$ superconformal quivers of any length away from the orbifold point (see~\cite{Nunez:2023loo} for long linear quivers), opening several avenues for future research.

A natural next step is to reproduce our strong-coupling predictions
directly from string theory, both at the level of the classical
worldsheet and by studying quantum fluctuations around it~\cite{Martinez:2025jjq,BarredoMartinez:2026wzn,BarredoMartinez:2026ksr}.
In particular, such an analysis could help elucidate the holographic
dual of SQCD, which is conjectured to be
described by noncritical strings \cite{Gadde:2009dj,Dei:2024frl}, but whose precise formulation
has not been fully understood.

Another promising direction is to combine our localization results
with the conformal bootstrap to extract dynamical information about
the non-BPS sector, a strategy that has proven to be powerful
in $\mathcal{N}=4$ SYM and related theories~\cite{Caron-Huot:2024tzr,Chester:2026uro}. The integrated correlators are a natural input, since they are sensitive to unprotected operators. Relations of this kind also fixed the first stringy corrections to graviton scattering in the dual of $\mathcal N=4$ SYM~\cite{Binder:2019jwn,Chester:2020dja}, and to gluon scattering in theories with flavor branes~\cite{Behan:2023fqq}. In planar $\mathcal N=2$ theories, they were known for matter in rank-two representations~\cite{Billo:2023kak,Billo:2024ftq,DeLillo:2025hal,DeLillo:2025stg,DeLillo:2026gyy} and for quivers at the orbifold point~\cite{Pini:2024uia,Pini:2024zwi,DeSmet:2025mbc,DeLillo:2025eqg,DeLillo:2026twl}, and our results now give those of the fundamental hypermultiplets at any values of the couplings.
It would also be interesting to study the long-quiver limit~\cite{Nunez:2023loo,Beccaria:2023qnu,Korchemsky:2025eyc,Martinez:2025jjq,BarredoMartinez:2026wzn,Akhond:2026emd}
of the $\mathbb{Z}_M$ orbifold theory with unequal gauge couplings
and investigate whether a nontrivial scaling regime emerges as
$M\to\infty$, see e.g.~\cite{Aharony:2015zea,Ouyang:2020hwd, Sobko:2024ohd,Mukhi:2002ck,Komatsu:2026tpi}.

Finally, the emergence of the Bessel kernel hints at
a deeper underlying structure. It would be particularly interesting
to explore its connection to the dynamical symmetry discussed
in~\cite{Pomoni:2021pbj,Bertle:2024djm,Bozkurt:2024tpz,Bozkurt:2025exl} and to understand what replaces the conventional
integrable structure away from the orbifold point.

\section*{Acknowledgements}
We thank Carlos Barredo Martínez, Grisha Korchemsky, Torben Skrzypek, and Kostya Zarembo for useful discussions. EP is supported by the European Research Council (ERC) under
the Consolidator Grant BrokenSymmetries (ERC-2021-CoG, grant agreement
No.~101044226). EP acknowledges support from the German
Research Foundation (DFG) under Germany's Excellence Strategy --
EXC 2121 Quantum Universe -- 390833306. DB acknowledges the support from KU Leuven grants iBOF-21-084 and C16/25/010. The work of CB
was supported by the Science and Technology Facilities Council (STFC) under the grant ST/X000753/1. The work of CB was partially supported by the European Research Council (ERC) under the European Union's Horizon 2020 research and innovation programme (grant agreement No. 865075) EXACTC. The work of CB is funded by UK Research and Innovation (UKRI) under the UK government's Horizon Europe funding Guarantee [grant number EP/X042618/1]. GL is supported by the Conselho Nacional de Desenvolvimento Científico e Tecnológico (CNPq) - Grant 141597/2025-9.

Various AI models were instrumental in this work (Claude 5.5 Opus, Claude 5.2 Fable and ChatGPT 6.3 Astra). We used AI to generalize our results to all balanced quivers, extend it to more supersymmetric observables and to compare our results to an extensive list of previous results in the literature. Everything was checked by the authors and we take full responsibility for the results.
\bibliography{references}

\clearpage

\onecolumngrid
\pdfbookmark[1]{Supplemental Material}{supplemental}
\begin{center}
{\LARGE\bfseries Supplemental Material}
\end{center}
\vspace{0.5em}
\twocolumngrid

\makeatletter
\renewcommand{\subsection}{\@startsection{subsection}{2}{\z@}{.8cm \@plus1ex \@minus .2ex}{.5cm}{\normalfont\large\bfseries\centering}}
\makeatother
\setcounter{subsection}{0}
\subsection*{Gaussian action and effective couplings}
In this section we present the derivation of the Gaussian form~\eqref{eq:gaussian-effective} of the localization matrix model, of the generalized Bessel kernel~\eqref{eq:bessel-kernel}, and of the equation for the effective couplings~\eqref{eq:effective-couplings}.

\vspace{0.5em}

\noindent\textbf{Localization matrix model.}
In terms of the eigenvalues $a_{I,i}$ of the traceless matrices $a_I$, the partition function~\eqref{eq:matrix-model} is
\begin{equation}\label{eq:Z-eigenvalues}
Z=\int da\prod_{I,\,i<j}(a_{I,i}-a_{I,j})^2\,e^{-\sum_{I,i}\frac{N_I}{2g_I^2}a_{I,i}^2}\,Z_{\text{1-loop}},
\end{equation}
with the constant from the angular integrals absorbed in the measure $da$.
The Vandermonde determinant comes from diagonalizing the matrices, the free piece is the Gaussian weight, and the one-loop piece, which contains all the interactions between different nodes, is~\cite{Pestun:2007rz}
\begin{equation}\label{eq:one-loop-explicit}
Z_{\text{1-loop}}=\frac{\prod_{I,J}\prod_{i,j}H(a_{I,i}-a_{J,j})^{\mathbb C^{IJ}/2}}
{\prod_{I}\prod_{i}H(a_{I,i})^{N_{\mathrm f,I}}},
\end{equation}
where $\log H(x)=\frac12\int_0^\infty\frac{dt}{t}\,\chi(t)\big(\cos tx-1+\tfrac12t^2x^2\big)$. The diagonal entries of $\mathbb C$ account for the vector multiplets, the off-diagonal entries for the bifundamental hypermultiplets, and the denominator for the fundamental ones. For quivers satisfying the conformality condition~\eqref{eq:quiver-balance}, the terms reorganize in a single quadratic form
\begin{equation}\label{eq:one-loop-centered}
\begin{aligned}
\log Z_{\text{1-loop}}={}&\sum_{I,J}\frac{\mathbb C^{IJ}}{4}\int_0^\infty\frac{dt}{t}\,\chi(t)\\
&\times\big(\operatorname{tr}e^{ita_I}-N_I\big)\big(\operatorname{tr}e^{-ita_J}-N_J\big). 
\end{aligned}
\end{equation}
This is exact at finite $N_I$, and for affine quivers it reduces to the double-trace action of~\cite{Fiol:2020ojn}. 

\vspace{0.5em}

\noindent\textbf{Bessel kernel.} For any set of numbers $h_I$, we can expand each of the factors in the second line in the Chebyshev polynomials $T_n(\cos\psi)=\cos n\psi$ of $a_I/2h_I$. By the Jacobi--Anger expansion $e^{iz\cos\psi}=J_0(z)+2\sum_{n\geq1}i^nJ_n(z)\cos n\psi$,
\begin{equation}\label{eq:modes}
\operatorname{tr}e^{ita_I}-N_I=\sum_{n\geq2}i^n\sqrt n\,J_n(2h_It)\,y^I_n ,
\end{equation}
with modes 
\begin{equation}\label{eq:der-modes}
y^I_n=\frac{2}{\sqrt n}\left[\operatorname{tr}T_n\!\Big(\frac{a_I}{2h_I}\Big)-N_I\cos\frac{\pi n}{2}\right].
\end{equation}
Inserting~\eqref{eq:modes} in~\eqref{eq:one-loop-centered} gives
\begin{equation}\label{eq:one-loop-kernel}
\log Z_{\text{1-loop}}=\frac12\,y^{\mathsf T}\mathbb K\,y,
\end{equation}
with the block Bessel kernel~\eqref{eq:bessel-kernel}; by symmetry, the phases $i^{n-m}$ reduce to $\cos\frac{\pi(n-m)}{2}$. 

\vspace{0.5em}
\noindent\textbf{Gaussian form.} At large $N_I$ the integral~\eqref{eq:Z-eigenvalues} is dominated by a saddle point, at which the eigenvalues of $a_I$ fill an interval $[-2\mu_I,2\mu_I]$, with $\mu_I$ to be determined by the saddle-point equations. Writing the eigenvalues as $x=2\mu_I\cos\psi$, $\psi\in[0,\pi]$, Chebyshev polynomials diagonalize the Vandermonde interaction, $\log|x-x'|=\log\mu_I-2\sum_{n\geq1}\cos n\psi\cos n\psi'/n$. We therefore expand the Vandermonde and free pieces in the modes adapted to the interval,
\begin{equation}\label{eq:der-modes-mu}
\tilde y^I_n=\frac{2}{\sqrt n}\left[\operatorname{tr}T_n\!\Big(\frac{a_I}{2\mu_I}\Big)-N_I\cos\frac{\pi n}{2}\right],
\end{equation}
in terms of which $\operatorname{tr}a_I^2=\sqrt2\,\mu_I^2\,\tilde y^I_2$. At planar order, the contribution from node $I$ to the exponent is then
\begin{equation}\label{eq:der-single-node}
N_I^2s_I-\frac12\sum_{n\geq2}\big(\tilde y^I_n-\mathsf y^I_n\big)^2,
\end{equation}
with $s_I=\log\mu_I-\mu_I^2/g_I^2+\mu_I^4/4g_I^4$ and
\begin{equation}\label{eq:background-vector}
\mathsf y^I_n=-\frac{2N_I}{\sqrt n}\left(\cos\frac{\pi n}{2}+\frac{\mu_I^2}{2g_I^2}\,\delta_{n,2}\right).
\end{equation}
The first term of $\mathsf y$ comes from the Vandermonde determinant and the second from the Gaussian weight.

So far, the one-loop piece~\eqref{eq:one-loop-kernel} is written in the modes $y$, with arbitrary $h_I$, and the other two pieces in the modes $\tilde y$, fixed by the eigenvalue support. The key idea is to choose
\begin{equation}\label{eq:h-equals-mu}
h_I=\mu_I,
\end{equation}
so that the two sets of modes coincide, $\tilde y=y$. The effective couplings $h_I$ are thus defined by the endpoints $\pm2h_I$ of the eigenvalue distributions. With this choice, the exponent of the planar matrix integral becomes quadratic in a single set of modes,
\begin{equation}\label{eq:der-exponent}
S=\sum_I N_I^2s_I-\frac12\,(y-\mathsf y)^{\mathsf T}(y-\mathsf y)+\frac12\,y^{\mathsf T}\mathbb K\,y ,
\end{equation}
and $\mathsf y$ is the source presented in the main text. Up to terms independent of $y$, this is the exponent of~\eqref{eq:gaussian-effective}.

\vspace{0.5em}
\noindent\textbf{Saddle point and effective couplings.} It is then immediate to find the saddle-point of this action,
\begin{equation}\label{eq:saddle-modes}
y_\star=(1-\mathbb K)^{-1}\mathsf y .
\end{equation}
From the modes $y$, we can reconstruct the density $\rho_I(\psi)$ of the eigenvalues $x=2h_I\cos\psi$, normalized so that $\int_0^\pi\rho_I\,d\psi=\pi$. By~\eqref{eq:der-modes},
\begin{equation}\label{eq:der-modes-fourier}
y^I_n=\frac{2N_I}{\sqrt n}\Big[\frac1\pi\int_0^\pi\!d\psi\,\rho_I(\psi)\cos n\psi-\cos\frac{\pi n}{2}\Big],
\end{equation}
and inverting it gives
\begin{equation}\label{eq:der-density-modes}
\rho_I(\psi)=1+\sum_{n\geq2}\Big(2\cos\frac{\pi n}{2}+\frac{\sqrt n}{N_I}\,y^I_n\Big)\cos n\psi .
\end{equation}
Plugging in the saddle point \eqref{eq:saddle-modes}, we find
\begin{equation}\label{eq:der-density}
\rho_I(\psi)=1-\frac{h_I^2}{g_I^2}\cos2\psi+\sum_{n\geq2}\frac{\sqrt n}{N_I}\Big[\frac{\mathbb K}{1-\mathbb K}\,\mathsf y\Big]^I_n\cos n\psi .
\end{equation}
For $\mathbb K=0$ and $h_I=g_I$ this is the Wigner semicircle, $\rho_I=2\sin^2\psi$. For generic $h_I$, however, we need to impose by hand that~\eqref{eq:der-density} vanishes at $\psi=0$ and $\psi=\pi$. The two conditions coincide and, after the introduction of the vector $(\mathsf x_I)^J_n=\delta^{IJ}\sqrt n$, we get equation~\eqref{eq:effective-couplings} for the effective couplings, one for each node, coupled through the kernel $\mathbb K$. 

\vspace{0.5em}
\noindent\textbf{Free energy.}
The value of~\eqref{eq:der-exponent} at the saddle point is $\sum_IN_I^2s_I+\frac12\mathsf y^{\mathsf T}\frac{\mathbb K}{1-\mathbb K}\mathsf y$. Subtracting its value for the decoupled Gaussian model, $\mathbb K=0$ and $h_I=g_I$, gives minus the planar free energy~\eqref{eq:planar-free-energy}.

\subsection*{Observables}
In this section we compute the correlation functions of Wilson loops and chiral primaries. In the matrix model both are single traces of the matrices $a_I$, inserted in the integral~\eqref{eq:Z-eigenvalues}. We therefore first derive a generating function for arbitrary single traces, and then specialize it to each observable.

In terms of the modes the insertions are simple, because every single trace is linear in $y$. Expanding a function $f$ on the interval $[-2h_I,2h_I]$ in Chebyshev polynomials, $f(2h_I\cos\psi)=f_0+2\sum_{n\geq1}f_n\cos n\psi$, and using~\eqref{eq:der-modes}, we find
\begin{equation}\label{eq:der-insertion}
\operatorname{tr}f(a_I)=N_If(0)+\mathsf u^{\mathsf T}y,\qquad
\mathsf u^J_n=\delta^{IJ}\sqrt n\,f_n .
\end{equation}
The constant is the value of the trace when all the eigenvalues are at the origin, where all the modes vanish, and the vector $\mathsf u$ collects the Chebyshev coefficients of $f$. Each observable is thus characterized by its vector.

We now introduce a source $t_a$ for each single trace $X_a$, with vector $\mathsf u_a$, by inserting $e^{\sum_at_aX_a}$ in the integral. Since the insertion is linear in the modes, it leaves the kernel unchanged and only shifts $\mathsf y\to\mathsf y+\sum_at_a\mathsf u_a$ in~\eqref{eq:gaussian-effective}. The saddle point moves to $y_\star+(1-\mathbb K)^{-1}\sum_at_a\mathsf u_a$, and evaluating the exponent there we obtain the generating function of the planar connected correlators,
\begin{equation}\label{eq:der-logZ}
\log \frac{Z[t]}{Z[0]}=\sum_at_a\langle X_a\rangle+\frac12\sum_{a,b}t_at_b\,\mathsf u_a^{\mathsf T}(1-\mathbb K)^{-1}\mathsf u_b+O(t^3).
\end{equation}

If the endpoints were to be held fixed, \eqref{eq:der-logZ} would have no terms of higher order, because the exponent is quadratic. The sources, however, also move the endpoints, since we need to impose again that the densities vanish there. This effect only starts to matter for the three-point functions, so we postpone its discussion until then, and focus first on the one- and two-point functions.

\vspace{0.5em}
\noindent\textbf{Wilson loop.} The linear term in~\eqref{eq:der-logZ} gives the one-point function $\langle X_a\rangle$, which is~\eqref{eq:der-insertion} evaluated at the saddle point $y=y_\star$. 

For the Wilson loop~\eqref{eq:wilson-loop-definition} we use the expansion $e^{z\cos\psi}=I_0(z)+2\sum_{n\geq1}I_n(z)\cos n\psi$ with $z=4\pi\alpha h_I$. It gives $W_I(\alpha)=1+\mathsf w_I(\alpha)^{\mathsf T}y$, with the vector $\mathsf w_I(\alpha)$ of~\eqref{eq:wilson-vector}, and by~\eqref{eq:saddle-modes} we find
\begin{equation}\label{eq:der-wilson-mean}
\begin{aligned}
\langle W_I(\alpha)\rangle&=1+\mathsf w_I(\alpha)^{\mathsf T}y_\star\\
&=1+\mathsf w_I(\alpha)^{\mathsf T}\mathsf y+\mathsf w_I(\alpha)^{\mathsf T}\frac{\mathbb K}{1-\mathbb K}\,\mathsf y .
\end{aligned}
\end{equation}
The first two terms can be summed by using the explicit form of $\mathsf w_I(\alpha)$ and $\mathsf y$,
\begin{equation}
1+\mathsf w_I(\alpha)^{\mathsf T}\mathsf y=I_0(4\pi\alpha h_I)-\frac{h_I^2}{g_I^2}\,I_2(4\pi\alpha h_I),
\end{equation}
and we recover~\eqref{eq:wilson-mean}.

\vspace{0.5em}
\noindent\textbf{Bremsstrahlung function.} The dependence of the Wilson loop on $\alpha$ gives another observable, the Bremsstrahlung function $B_I$. The two are related by~\cite{Fiol:2015spa,Bianchi:2019dlw}
\begin{equation}\label{eq:bremsstrahlung-definition}
B_I=\frac{1}{4\pi^2}\,\partial_\alpha\log\langle W_I(\alpha)\rangle\Big|_{\alpha=1} .
\end{equation}
This comes from placing the loop on an ellipsoid. At first order in the deformation of the sphere, the only change in the matrix model is the weight of the loop.

We therefore only need the derivative of~\eqref{eq:wilson-mean} at $\alpha=1$. The endpoints do not depend on $\alpha$, so the derivative only acts on the Bessel functions. With $z=4\pi h_I$, we find
\begin{equation}\label{eq:der-wilson-derivative}
\partial_\alpha\langle W_I(\alpha)\rangle\big|_{\alpha=1}=zI_1(z)-\frac{h_I^2}{g_I^2}zI_2'(z)+\dot{\mathsf w}_I^{\mathsf T}\frac{\mathbb K}{1-\mathbb K}\mathsf y ,
\end{equation}
where $\dot{\mathsf w}_I$ is the derivative of the vector~\eqref{eq:wilson-vector}, with components $\frac{\delta^{IJ}}{N_I}\sqrt n\,z\,I_n'(z)$. The ratio $h_I^2/g_I^2$ is given by the equation for the effective couplings~\eqref{eq:effective-couplings}, which involves the same vector $\frac{\mathbb K}{1-\mathbb K}\,\mathsf y$. Using it, together with the identity $z\,I_2'(z)=z\,I_1(z)-2I_2(z)$, the terms without $\mathbb K$ add up to $2I_2(z)$, and we obtain
\begin{equation}\label{eq:bremsstrahlung-resolvent}
B_I=\frac{1}{4\pi^2\langle W_I\rangle}\Big[2I_2(4\pi h_I)+\mathsf b_I^{\mathsf T}\,\frac{\mathbb K}{1-\mathbb K}\,\mathsf y\Big] .
\end{equation}
The vector $\mathsf b_I=\dot{\mathsf w}_I-\frac{1}{N_I}z\,I_2'(z)\,\mathsf x_I$ collects the terms with $\mathbb K$, and its components are
\begin{equation}\label{eq:bremsstrahlung-vector}
(\mathsf b_I)^J_n=\frac{\delta^{IJ}}{N_I}\sqrt n\,4\pi h_I\big[I_n'(4\pi h_I)-I_2'(4\pi h_I)\big] .
\end{equation}
For affine quivers at equal couplings~\eqref{afinneEqualRelation} the second term of~\eqref{eq:bremsstrahlung-resolvent} vanishes. Since $\langle W_I\rangle=I_1(4\pi g)/2\pi g$ in this case, we recover the $\mathcal N=4$ SYM result $B_I=\frac{g}{\pi}\frac{I_2(4\pi g)}{I_1(4\pi g)}$~\cite{Correa:2012at}.

\vspace{0.5em}
\noindent\textbf{Two-point functions.} The quadratic term in~\eqref{eq:der-logZ} gives the two-point functions,
\begin{equation}\label{eq:der-two-point}
\langle X_aX_b\rangle_c=\mathsf u_a^{\mathsf T}(1-\mathbb K)^{-1}\mathsf u_b .
\end{equation}
All that is left is to find the vector of each observable. For the Wilson loop, it is~\eqref{eq:wilson-vector}. The chiral primary $\mathcal O_L^I$ is built from $\operatorname{tr}a_I^L$, whose vector has $\mathsf z_L^I$ of~\eqref{eq:chiral-mode-vector} as its highest component and all the others at $n<L$. On $S^4$, this operator mixes with those of lower dimension at all nodes, and we have to orthogonalize it against them. For theories with a single coupling, it was shown in~\cite{Beccaria:2020hgy,Billo:2021rdb} that this Gram--Schmidt procedure simply removes the lower modes from the kernel. The argument only uses the Gaussian form of the action, so it also holds here, and the vector $\mathsf c$ of $\mathcal O_L^I$ satisfies
\begin{equation}\label{eq:der-chiral}
(1-\mathbb K)^{-1}\mathsf c=(1-\mathbb K_L)^{-1}\mathsf z_L^I .
\end{equation}

We can now collect the three types of two-point functions. When there is a chiral primary, we contract~\eqref{eq:der-chiral} with the vector of the other operator, which is $\mathsf w_I$ for a Wilson loop, while for a second chiral primary only the component $\mathsf z_L^J$ contributes. For two Wilson loops there is nothing to orthogonalize, and we use~\eqref{eq:der-two-point} directly. We find
\begin{align}
\langle\mathcal O_L^I\overline{\mathcal O}_L^J\rangle
&={\mathsf z_L^I}^{\mathsf T}(1-\mathbb K_L)^{-1}\mathsf z_L^J ,\label{eq:der-chiral-two-point}\\
\langle W_I\overline{\mathcal O}_L^J\rangle_c
&=\mathsf w_I^{\mathsf T}(1-\mathbb K_L)^{-1}\mathsf z_L^J ,\label{eq:wilson-chiral}\\
\langle W_IW_J\rangle_c
&=\mathsf w_I^{\mathsf T}(1-\mathbb K)^{-1}\mathsf w_J ,\label{eq:wilson-two-point}
\end{align}
the first of which is~\eqref{eq:chiral-two-point}, and the other two are~\eqref{eq:wilson-correlators}. The restricted kernel $\mathbb K_L$ appears whenever there is a chiral primary, because chiral primaries are orthogonal to all the modes with $n<L$, while for two Wilson loops all the modes contribute and we find the full kernel $\mathbb K$. For Wilson loops of general weight, we only need to replace $\mathsf w_I$ by $\mathsf w_I(\alpha)$.

\vspace{0.5em}
\noindent\textbf{Three-point functions.} The three-point functions come from the terms of order $t^3$ in~\eqref{eq:der-logZ}, which are entirely due to the displacement of the endpoints. The simplest way to compute them is to ask how the two-point functions respond to a third source. The derivation of~\eqref{eq:der-two-point} also holds when the sources are turned on, as long as we use the effective couplings $h_A$ in their presence. The two-point functions therefore depend on the third source only through the $h_A$, and we have
\begin{equation}\label{eq:der-third}
\langle X_aX_bX_c\rangle_c=\sum_{A=1}^M\frac{\partial h_A}{\partial t_c}\,\frac{\partial}{\partial h_A}\langle X_aX_b\rangle_c .
\end{equation}
Here we take each operator to be either even or odd under $a_I\to-a_I$. The correlator vanishes unless the number of odd operators is even, so at least one of the three is even. We choose it to be $X_c$, so that its source preserves the symmetry of the intervals $[-2h_A,2h_A]$. We now compute the two factors.

The effective couplings change because the source spoils the condition that the densities vanish at the endpoints. At fixed $h_A$, the source shifts the modes by $t_c(1-\mathbb K)^{-1}\mathsf u_c$, and by~\eqref{eq:der-density-modes} the density at $\psi=0$ by $t_cE_A[\mathsf u_c]/N_A$, where
\begin{equation}\label{eq:der-edge-value}
E_A[\mathsf u]=\mathsf x_A^{\mathsf T}(1-\mathbb K)^{-1}\mathsf u
\end{equation}
is the edge value of the vector $\mathsf u$ at node $A$. Adding this to the expansion of~\eqref{eq:der-density} around $\psi=0$, we find
\begin{equation}\label{eq:der-edge}
N_A\rho_A(\psi)\simeq2\Delta_A\,\psi^2+t_c\,E_A[\mathsf u_c] ,
\end{equation}
with $\Delta_A$ given in~\eqref{eq:edge-stiffness}. The density does not vanish at $\psi=0$ because the endpoint has moved, while $\psi$ is still the angle of the old interval. In terms of the new angle, $x=2(h_A+\delta h_A)\cos\psi'$, it vanishes again as $2\Delta_A\,\psi'^2$. Close to the endpoint, the two angles are related by $\psi'^2\simeq\psi^2+2\,\delta h_A/h_A$. To first order in $\delta h_A$ we have
\begin{equation}\label{eq:der-edge-shift}
N_A\rho_A(\psi)\simeq2\Delta_A\,\psi'^2\,\frac{d\psi'}{d\psi}\simeq2\Delta_A\Big(\psi^2+\frac{\delta h_A}{h_A}\Big) .
\end{equation}
Comparing with~\eqref{eq:der-edge}, we find
\begin{equation}\label{eq:der-dh}
\frac{\partial h_A}{\partial t_c}=\frac{h_A}{2\Delta_A}\,E_A[\mathsf u_c] .
\end{equation}

For the second factor, we need to know how the two-point function~\eqref{eq:der-two-point} changes with $h_A$. The traces and the one-loop piece are the same functions of the matrices for any $h_A$. The Vandermonde determinant, however, contributes $-\frac12y^{\mathsf T}y$ to the exponent only in the modes adapted to the interval, so this term does change. From $h\,\partial_hT_n(\frac{x}{2h})=-n\,[T_n+2T_{n-2}+2T_{n-4}+\dots]$ we find, for modes of the same parity,
\begin{equation}\label{eq:der-dV}
h_A\frac{\partial}{\partial h_A}\Big(-\frac12\,y^{\mathsf T}y\Big)=\big(\mathsf x_A^{\mathsf T}y\big)^2 .
\end{equation}
In~\eqref{eq:der-two-point}, this replaces $1-\mathbb K$ by $1-\mathbb K-\frac{2\,\delta h_A}{h_A}\,\mathsf x_A\mathsf x_A^{\mathsf T}$. Expanding the inverse to first order, we find
\begin{equation}\label{eq:der-dprop}
\frac{\partial}{\partial h_A}\langle X_aX_b\rangle_c=\frac{2}{h_A}\,E_A[\mathsf u_a]\,E_A[\mathsf u_b] ,
\end{equation}
which is again given by the edge values. Alternatively, one could arrive at the same result for chiral operators by taking derivatives of the explicit two-point functions as given in~\eqref{eq:der-chiral-two-point}.

Putting the two factors together, we obtain
\begin{equation}\label{eq:der-three-point}
\langle X_aX_bX_c\rangle_c=\sum_{A=1}^M\frac{E_A[\mathsf u_a]\,E_A[\mathsf u_b]\,E_A[\mathsf u_c]}{\Delta_A} .
\end{equation}
Although we singled out $X_c$, the result is symmetric in the three operators, as it should be. Each operator contributes its edge value, and $1/\Delta_A$ plays the role of a cubic coupling at the endpoints of node $A$.

For the chiral primaries,~\eqref{eq:der-chiral} gives the edge value $E_A[\mathsf c]$, which is the leg $\Lambda_L^{IA}\equiv\mathsf x_A^{\mathsf T}(1-\mathbb K_L)^{-1}\mathsf z_L^I$ of~\eqref{eq:chiral-leg}. For extremal correlators, $L_3=L_1+L_2$, we find
\begin{equation}\label{eq:der-chiral-three-point}
\langle\mathcal O_{L_1}^I\mathcal O_{L_2}^J\overline{\mathcal O}_{L_3}^K\rangle=\sum_{A=1}^M\frac{\Lambda_{L_1}^{IA}\,\Lambda_{L_2}^{JA}\,\Lambda_{L_3}^{KA}}{\Delta_A},
\end{equation}
which is~\eqref{eq:chiral-three-point-main}. 

Wilson loops, on the other hand, have no definite parity and then we need to split them into their even and odd parts. The products with an even number of odd parts are selected by a sum over a sign $\sigma=\pm1$,
\begin{equation}\label{eq:wilson-three-point}
\langle W_{I_1}W_{I_2}W_{I_3}\rangle_c=\sum_{A=1}^M\frac{1}{2\Delta_A}\sum_{\sigma=\pm1}\prod_{a=1}^3E^\sigma_A[\mathsf w_{I_a}],
\end{equation}
where $E^\sigma_A$ is defined as in~\eqref{eq:der-edge-value}, with $\mathsf x_A$ replaced by $(\mathsf x_{A\sigma})^J_n=\delta^{AJ}\sigma^n\sqrt n$. The two terms are the contributions of the two endpoints $2\sigma h_A = \pm 2 h_A$.

The structure of this result is familiar from matrix models. In the topological recursion of Eynard and Orantin~\cite[Theorem~4.1]{Eynard:2007kz}, and in its extension to several types of interacting eigenvalues~\cite{Borot:2013lpa}, planar three-point functions are also sums over the endpoints of the eigenvalue densities, with one factor for each operator.

\vspace{0.5em}
\noindent\textbf{Integrated bulk correlators.}
Another class of observables accessible through localization
is provided by the integrated correlators of flavor moment
maps. At each node $I$ with fundamental hypermultiplets,
the flavor moment maps $\mu_I^a\sim\widetilde Q_I T^a Q_I$
are the superconformal primaries of the conserved flavor-current
multiplets, with protected dimension $\Delta=2$, where $T^a$
are the generators of the flavor symmetry.

Turning on masses for the fundamental hypermultiplets amounts
to coupling these multiplets to background vector multiplets.
Supersymmetric Ward identities then relate fourth-order mass
derivatives of $\log Z$ to integrated four-point functions of
the flavor moment maps~\cite{Chester:2022sqb,Pini:2024uia}.

In the matrix model, the masses enter through the one-loop
determinant of the fundamental hypermultiplets, modifying the
source while leaving the Bessel kernel unchanged. At node $I$,
we split the $N_{\mathrm f,I}$ fundamentals into two equal
groups with masses $\pm m_I$, so that the partition function
is even in each $m_I$. 
Indeed, the masses replace $H(a_{I,i})^{N_{\mathrm f,I}}$ in~\eqref{eq:one-loop-explicit} by $[H(a_{I,i}+m_I)H(a_{I,i}-m_I)]^{N_{\mathrm f,I}/2}$. Its logarithm is a single trace, so it is linear in the modes $y$, and expanding it in the masses we find
\begin{equation}\label{eq:mass-source}
\begin{aligned}
\log\frac{Z_{\text{1-loop}}(\mathbf m)}{Z_{\text{1-loop}}(0)}
={}&\sum_I N_{\mathrm f,I}N_I\Big[\frac{m_I^2}{4}\,\omega_{I1}^{\mathsf T}y\\
&+\frac{m_I^4}{2}\Big(\zeta(3)-\frac1{24}\,\omega_{I3}^{\mathsf T}y\Big)\Big]+O(m^6),
\end{aligned}
\end{equation}
with the vectors $\omega_{Ik}$ of~\eqref{eq:mass-vector-main}. The generating function~\eqref{eq:der-logZ} then gives~\eqref{eq:integrated-main}.
The first term arises from four mass derivatives acting on
a single fundamental one-loop contribution, with $12\zeta(3)$ the value in the free theory, while the second
is the connected correlator of two quadratic mass insertions.
For a general traceless flavor mass matrix $\mathbf M$ at a single
node, these correspond to the single- and double-trace
flavor structures, respectively,
\begin{equation}\label{eq:quartic-mass-terms}
\log Z\supset
\frac{N_I}{2}\,c_{\rm s}\operatorname{tr}\mathbf M^4
+\frac14\,c_{\rm d}
\big(\operatorname{tr}\mathbf M^2\big)^2.
\end{equation}
In particular, specializing~\eqref{eq:integrated-main}
to $I=J$, we obtain
\begin{align*}
c_{\rm s}
&=\zeta(3)-\frac1{24}\mathsf y^{\mathsf T}
(1-\mathbb K)^{-1}\omega_{I3},\\
c_{\rm d}
&=\frac{N_I^2}{8}\,
\omega_{I1}^{\mathsf T}(1-\mathbb K)^{-1}\omega_{I1}.
\end{align*}
We will use these expressions below to study the strong
coupling behavior of the flavor sector of $\mathcal N=2$
SQCD.

\vspace{0.5em}
\noindent\textbf{Integrated Wilson-line correlator.} Two mass derivatives of the logarithm of the Wilson-loop mean give the integrated correlator of two flavor moment maps in the presence of the line at node $I$~\cite{Dempsey:2024vkf,Pini:2024zwi}. For the paired fundamental mass at node $J$, this is
\begin{equation}\label{eq:integrated-wilson-mass}
\left.\partial_{m_J}^2\log\langle W_I\rangle_{\mathbf m}
\right|_{\mathbf m=0}
=\frac{N_{\mathrm f,J}N_J}{2\langle W_I\rangle}\,
\mathsf w_I^{\mathsf T}(1-\mathbb K)^{-1}\omega_{J1}.
\end{equation}
For SQCD at strong coupling, we evaluate it in~\eqref{eq:sqcd-integrated-wilson} below.

\subsection*{Mean-field picture: Hubbard--Stratonovich form}
The derivation of the Gaussian action given above is short because it expands the matrices, from the start, in
Chebyshev polynomials on the intervals $[-2h_I,2h_I]$ that the eigenvalues actually
fill. Here we sketch an alternative derivation, based on the Hubbard--Stratonovich
transformation of~\cite{Beccaria:2023kbl}. This derivation can be carried out in full detail; however, here we only highlight the three important features of our formulas: why the saddle
moves away from the orbifold point, why the action is nevertheless Gaussian, and
why every vector comes with the resolvent $(1-\mathbb K)^{-1}$.

The nodes interact only through the one-loop piece~\eqref{eq:one-loop-kernel},
which is bilinear in single traces. We use the Hubbard--Stratonovich trick to linearize the interaction and obtain a set of independent
single-matrix models with single-trace potentials. After this we compute the eigenvalue density of the one-matrix model to obtain the effective couplings and find the correct basis in which the matrix model can be expressed in terms of Bessel kernels. Then we arrive at the representation of the partition function with an auxiliary field $J^I_n$
for each mode $y^I_n$ as defined in~\eqref{eq:der-modes}, and add an external source $t^I_n$,
\begin{equation}\label{eq:HS-external}
\begin{aligned}
 Z[t]&=\mathcal N\int_\Gamma dJ\,
 e^{-\frac12J^{\mathsf T}\mathbb K^{-1}J+\sum_I\mathcal W_I(J_I+t_I)},\\
 e^{\mathcal W_I(J_I)}&=\int da_I\,
 e^{-\frac{N_I}{2g_I^2}\operatorname{tr}a_I^2+J_I^{\mathsf T}y^I}.
\end{aligned}
\end{equation}
The integral runs over the range of $\mathbb K$, with imaginary contours for
negative eigenvalues. Each node is now a single-matrix model with a source, and the
quiver enters only through the propagator $\mathbb K$. The external sources enter only
through $J+t$: an insertion acts on a node exactly like the mean field, so all it
can do is displace the saddle.

\vspace{0.5em}
\noindent\textbf{Mean field and shifted saddle.} Since $\mathcal W_I=O(N^2)$, the
integral is dominated by the saddle point
\begin{equation}\label{eq:HS-saddle}
 J_\star=\mathbb K\,y_\star,\qquad y_\star^I=\mathcal W_I'(J_{\star,I}+t_I).
\end{equation}
This is a mean-field equation: node $I$ sits in the potential $J_{\star,I}$ created
by the average traces of all the nodes coupled to it, itself included, which in turn
depend on the potential they feel. For affine quivers at equal couplings these averages are proportional to
$N_J$ and cancel by~\eqref{eq:quiver-balance}: $J_\star=0$, the densities remain
semicircles, and the nodes interact only through fluctuations. Away from this point
$J_\star=O(N)$. Since $\mathcal W_I^{(k)}=O(N^{2-k})$, every term
$\mathcal W_I^{(k)}J_\star^k$ of the expansion around the Gaussian model is of
order $N^2$. The mean field is not a perturbation: it deforms the densities at
leading order and moves their endpoints from $2g_I$ to $2h_I$, as fixed
self-consistently by~\eqref{eq:effective-couplings}.

\vspace{0.5em}
\noindent\textbf{Why the action is still Gaussian.} A single-matrix model in a
generic potential is not Gaussian in its traces. Its planar connected two-point
function, however, is universal: for a one-cut density it depends on the potential
only through the endpoints~\cite{Ambjorn:1990ji,Brezin:1993qg}. In the Chebyshev
modes of $[-2h_I,2h_I]$ it is the identity. This is the content
of~\eqref{eq:der-single-node}: $\mathcal W_I'=\mathsf y_I+J_{\star,I}$ and
$\mathcal W_I''=1$ at $t=0$. The effect of the mean field on the quadratic action
is thus absorbed in the effective couplings, and~\eqref{eq:HS-saddle}
becomes~\eqref{eq:saddle-modes}.

\vspace{0.5em}
\noindent\textbf{Dressed sources.} Inserting an observable turns on $t$. A source
at one node changes the average traces there, which changes the mean field there
and at its neighbors, and so on. To first order,
\begin{equation}\label{eq:HS-shift}
 t+\delta J_\star=(1-\mathbb K)^{-1}t=t+\mathbb K\,t+\mathbb K^2t+\dots,
\end{equation}
where each power of $\mathbb K\propto\mathbb C$ is one more exchange along the
links of the quiver. A source for the quiver is a source for decoupled nodes,
dressed by its propagation through the quiver: this is the origin of the resolvent
in the main text. Likewise, the last term of~\eqref{eq:wilson-mean} is the mean field
seen by the loop, $\mathsf w_I(\alpha)^{\mathsf T}J_\star$, while the first two are the
contribution of the Gaussian potential on the interval $[-2h_I,2h_I]$.

\vspace{0.5em}
\noindent\textbf{Correlators.} Since the exponent is stationary,
$\partial_t\log Z=y_\star(t)$, and the planar correlators are tree diagrams, with
vertices $\mathcal W_I^{(k)}$ and the dressed sources~\eqref{eq:HS-shift} on the
legs. With $\mathcal W_I''=1$ we recover the quadratic term of~\eqref{eq:der-logZ}.
Because $\mathcal W_A''$ depends on the potential only through the endpoints, the
cubic vertex $\mathcal W_A'''$ is the response of the endpoints of node $A$ to a
source. It is localized there, with strength $1/\Delta_A$ of~\eqref{eq:edge-stiffness}, set by the slope of the
density, and gives~\eqref{eq:der-three-point}: three dressed sources meeting at an
endpoint.

Writing $J=J_\star+\xi$, the fluctuations $\xi$ are of order one and their
interactions are suppressed by $\mathcal W_I^{(k)}=O(N^{2-k})$. Thus, although all
orders in $J$ determine the saddle, only quadratic fluctuations contribute at order
$N^0$, giving $\frac12\log\det(1-\mathbb K)$ in the free energy. At the orbifold
point this is the complete answer at this order, as in~\cite{Beccaria:2023kbl}; away from it, the order
$N^0$ terms of $\mathcal W_I$ at the shifted saddle must also be included.

\subsection*{Strong coupling details}

In this section we compute the Wilson loops~\eqref{eq:wilson-loop-definition} of the $\mathbb Z_2$ quiver at strong coupling, for any weight $\alpha$. We first use the solution of~\cite{Zarembo:2020tpf} to obtain them at leading order, and then show how to go to higher orders without solving the saddle-point equations again. The same method then gives their correlators with a chiral primary, and from them the two- and three-point functions of the main text.

\vspace{0.5em}
\noindent\textbf{Wilson loop: leading order.} At strong coupling the eigenvalues spread over intervals of length of order $\sqrt\lambda$. The one-loop part of the interaction between them grows with the distance, and locks the densities of the two nodes together~\cite{Rey:2010ry}. In the \textit{bulk} of the intervals, both are given by the semicircle of $\mathcal N=4$ SYM at the coupling $\lambda$ of~\eqref{eq:strong-angles}. They only differ at the \textit{edge}, at distances of order one from the endpoints. The Wilson loops depend exponentially on the eigenvalues, so they are controlled by the edge.

The idea of~\cite{Zarembo:2020tpf} is to solve the saddle-point integral equations separately in the two regions, and to match the solutions where both are valid. Seen from one endpoint, the other one is infinitely far away, so at the edge the equations become a Wiener--Hopf problem on a half-line, which can be solved exactly. The couplings do not appear in this problem, whose only parameter is the distance between the endpoints of the two densities, or equivalently the angle $\theta'$ of the main text, $\tan\frac{\theta'}2=e^{\pi(h_1-h_2)}$. The matching with the bulk gives $\theta'\simeq\theta$ at leading order, so the ratio of the loops to those of $\mathcal N=4$ SYM depends only on this angle. While~\cite{Zarembo:2020tpf} considers $\alpha=1$, the same density gives the loops for any weight,
\begin{gather}
\frac{\langle W_I(\alpha)\rangle}{\langle W_{\mathcal N=4}\rangle(\alpha^2\lambda)}\simeq w_I(\theta;\alpha),\label{eq:sc-w}\\
w_1(\theta;\alpha)=\frac{\Gamma(\alpha+\frac12)^2}{\sqrt\pi\,\Gamma(2\alpha+\frac12)}\,{}_2F_1\big(2\alpha,2\alpha;2\alpha+\tfrac12;\sin^2\tfrac\theta2\big),\nonumber
\end{gather}
and $w_2(\theta;\alpha)=w_1(\pi-\theta;\alpha)$. At $\alpha=1$ we recover $w_1=(1-\theta\cot\theta)/\sin^2\theta$, and the functions~\eqref{eq:wUwT} of the main text are $w_T=w_1-w_2$ and $w_U=(1-\frac\theta\pi)w_1+\frac\theta\pi w_2$.

\vspace{0.5em}
\noindent\textbf{Wilson loop: corrections.} Higher orders could be computed in the same way, by solving the equations again at each order. There is a simpler way, because we know the form of the corrections in each region, and the weight $\alpha$ allows us to fix all the unknown constants. The loop is dominated by the eigenvalues at distances of order $1/\alpha$ from the endpoint, so $\alpha$ tells us where we are looking: at the edge for $\alpha\sim1$, and in the bulk for $\alpha\sim1/\sqrt\lambda$. For $1/\sqrt\lambda\ll\alpha\ll1$ both descriptions are valid, and they have to agree. At leading order this is equivalent to the matching of~\cite{Zarembo:2020tpf}.

The equations at the edge are linear and do not contain the coupling $\lambda$, so the corrections are other solutions of the same equations. In the bulk, the sum of the equations of the two nodes and the derivative of their difference are
\begin{equation}\label{eq:sc-bulk}
\begin{aligned}
\int dx'\,\frac{\rho_1(x')+\rho_2(x')}{x-x'}&=\frac{16\pi^2}\lambda\,x,\\
\int dx'\,\big[\rho_1(x')-\rho_2(x')\big]\log|x-x'|&=\frac{4\pi}\lambda\,(2\theta-\pi),
\end{aligned}
\end{equation}
where $\rho_I(x)$ are the densities, normalized to one, and the logarithm comes from the interaction that locks them. The corrections are solutions that are singular at the endpoints. The ratio between the Wilson loop and its $\mathcal{N}=4$ SYM counterpart then takes the form
\begin{equation}
\begin{aligned}
\text{edge:}\quad&w_I(\theta_W;\alpha)\,e^{\alpha\eta},\\
\text{bulk:}\quad&1+c_I\,\alpha^2+\tilde c_I\,\alpha^3\,\frac{I_0(\alpha\sqrt\lambda)}{I_1(\alpha\sqrt\lambda)}+\dots,
\end{aligned}
\end{equation}
where $\theta_W$, which can contain powers of $1/\alpha$, and $\eta$ are the same for the two nodes. The second equation of~\eqref{eq:sc-bulk} fixes $c_1-c_2=2\pi(2\theta-\pi)$ exactly, and everything else follows from comparing the two expansions, order by order in $\alpha$ and $1/\sqrt\lambda$. For example, the terms of order $\alpha^3$ give $\tilde c_1-\tilde c_2=8\pi\,\mathrm{Cl}_2(2\theta)$. Since $I_0/I_1\simeq1+1/(2\alpha\sqrt\lambda)$, they also contribute at order $\alpha^2$, which gives $4\pi(\theta_W-\theta)\simeq4\pi\,\mathrm{Cl}_2(2\theta)/\sqrt\lambda$. We find
\begin{equation}\label{eq:sc-wilson}
\begin{aligned}
\theta_W&=\theta+\frac{\mathrm{Cl}_2(2\theta)}{\sqrt\lambda}+\frac{\mathrm{Cl}_2(2\theta)}{\lambda}\Big(\frac{3}{4\alpha}-\mathrm{Cl}_1(2\theta)\Big),\\
\eta&=\frac3\lambda\big[\mathrm{Cl}_3(2\theta)-\mathrm{Cl}_3(\pi)\big],
\end{aligned}
\end{equation}
up to corrections of order $\lambda^{-3/2}$. For $\alpha\to\infty$ the loops only see the endpoints, and $\theta_W$ becomes $\theta'$, so that $\theta_W=\theta'+3\,\mathrm{Cl}_2(2\theta)/(4\alpha\lambda)$. We have checked this result against the numerical evaluation of~\eqref{eq:wilson-mean} at large $\lambda$.

The corrections are the same for the two nodes, so they keep this form for the combinations $W_U$ and $W_T$, and at $\alpha=1$ they reduce to those of the main text. They vanish at equal couplings, $\theta=\frac\pi2$, as required by planar equivalence with $\mathcal N=4$ SYM. To our knowledge, they are new. A correction of order $1/\sqrt\lambda$ to the results of~\cite{Zarembo:2020tpf,Ouyang:2020hwd} was only observed numerically, in~\cite{Beccaria:2021ksw}.

\vspace{0.5em}
\noindent\textbf{Chiral primaries.} The same method gives the correlators~\eqref{eq:wilson-chiral} of a loop with a chiral primary. We compute them for the operators $U_L$ and $T_L$ of the main text, first at leading order, where $\theta_L=\theta$. For $L=2$ there is nothing new to compute: since $\operatorname{tr}a_I^2$ multiplies the inverse coupling in the action, inserting it is the same as taking a derivative with respect to the couplings. For $\langle W_I(\alpha)\rangle$, the derivative in $\lambda$ inserts $U_2$ and only moves the endpoints, while the derivative in $\theta$ inserts $T_2$ and only changes the angle.

For any $L$, the operator adds a polynomial of degree $L-1$ to the saddle-point equations, and the correlator measures the change of the densities at first order. At the edge this polynomial does not appear, just like the couplings, so the solution can only change in the same two ways. For the loops, moving the endpoints gives a factor of $\alpha$, and changing the angle gives $\partial_\theta w_I$. In the bulk the densities are locked, and they respond together to the sum of the polynomials of the two nodes. For $U_L$ this gives the same Bessel function $I_L(\alpha\sqrt\lambda)$ as in $\mathcal N=4$ SYM~\cite{Semenoff:2001xp}. For $T_L$ the sum vanishes, and we need the second equation of~\eqref{eq:sc-bulk}, which after one more derivative becomes that of $\mathcal N=4$ SYM. Since $T_L$ is orthogonal to the lower operators, the loop has to start at order $\alpha^L$. This selects the derivative in $x$ of the previous solution, with $L-1$ instead of $L$, which for the loops gives $\alpha\,I_{L-1}(\alpha\sqrt\lambda)$.

The two regions have to agree for $1/\sqrt\lambda\ll\alpha\ll1$, where $w_I\simeq1$ and $\partial_\theta w_I\propto\alpha^2$. As for $L=2$, we find that $U_L$ moves the endpoints and $T_L$ changes the angle. For normalized operators this gives
\begin{equation}\label{eq:sc-primary}
\begin{aligned}
\frac{N\langle W_I(\alpha)\overline U_L\rangle_c}{\sqrt{\langle U_L\overline U_L\rangle}}&\simeq\sqrt{\tfrac L2}\,I_L(\alpha\sqrt\lambda)\,w_I(\theta;\alpha),\\
\frac{N\langle W_I(\alpha)\overline T_L\rangle_c}{\sqrt{\langle T_L\overline T_L\rangle}}&\simeq\sqrt{\tfrac{L-1}2}\,I_{L-1}(\alpha\sqrt\lambda)\,\frac{\partial_\theta w_I(\theta;\alpha)}{2\alpha},
\end{aligned}
\end{equation}
for any weight. The prefactor of the first line is the result of $\mathcal N=4$ SYM, $\sqrt L\,I_L(\alpha\sqrt\lambda)$, divided by $\sqrt2$ because the loop is at one node and the operator is shared between the two.

The corrections follow as for the loops. In the bulk, each new term has one more power of $\alpha$ and a Bessel function of lower index: $\alpha\,I_{L-1}$, $\alpha^2I_{L-2}$, and so on. The equations only fix the difference between the two nodes of the coefficient of $\alpha\,I_{L-1}$, and everything else follows from the matching. For $\alpha\sim1$ we find that the corrections only change the functions in~\eqref{eq:sc-primary},
\begin{equation}\label{eq:sc-primary-corrections}
\begin{aligned}
w_I(\theta;\alpha)&\to w_I(\theta_{W,L};\alpha)\,e^{\alpha\eta},\\
\partial_\theta w_I(\theta;\alpha)&\to\Big(\frac{\lambda}{\lambda'}\Big)^{1/4}(\partial_\theta w_I)(\theta_W;\alpha),
\end{aligned}
\end{equation}
up to relative corrections of order $\lambda^{-3/2}$ in the first line, and of order $1/\lambda$ in the second one. Here $\lambda'$ is the twisted coupling of the main text, $\sqrt{\lambda'}=\sqrt\lambda-4\log(2\sin\theta')$, and $\theta_{W,L}=\theta'+(4L^2-1)\,\mathrm{Cl}_2(2\theta)/(4\alpha\lambda)$, so that $L=1$ gives back the loops~\eqref{eq:sc-wilson}. We have checked these formulas against the numerical evaluation of~\eqref{eq:wilson-chiral}.

\vspace{0.5em}
\noindent\textbf{Two-point functions.} The coupling $\lambda'$ comes from the bulk and, like $\theta_W$, it follows from $\tilde c_1-\tilde c_2$. The first correction to $T_L$ replaces $\lambda$ by $\lambda'$ in the difference between the two nodes, which is proportional to $\alpha\,I_{L-1}(\alpha\sqrt{\lambda'})$. For large arguments, this gives the factor of $(\lambda/\lambda')^{1/4}$ in~\eqref{eq:sc-primary-corrections}. For small $\alpha$, the first term of the loop that contributes is $\operatorname{tr}a_I^L$, so its coefficient gives the two-point functions: they are proportional to $\lambda'^{L-1}$ for $T_L$, and to $\lambda^L$ for $U_L$, which keeps $I_L(\alpha\sqrt\lambda)$. The angle $\theta_L$ is fixed by $\langle U_L\overline T_L\rangle=0$. The next order follows in the same way, and we recover the results of the main text.

\vspace{0.5em}
\noindent\textbf{Three-point functions.} For $\alpha\to\infty$ the loops only see the endpoints, and they give all the ingredients of the three-point functions~\eqref{eq:chiral-three-point-main}. In this limit the vector $\mathsf w_A(\alpha)$ is proportional to $\mathsf x_A$, so $\langle W_A(\alpha)\overline X_L\rangle_c$ gives the leg~\eqref{eq:chiral-leg} of $X_L$, while $\langle W_A(\alpha)\rangle$ gives $\Delta_A$, which controls the density at the endpoint~\eqref{eq:der-edge}. The functions $w_I$ become elementary, $w_1\simeq\sqrt2\cos\frac\theta2\,(1+\cos\theta)^{-2\alpha}$, where the last factor comes from the position of the endpoint. With the operators normalized as in~\eqref{eq:sc-primary}, the legs $\Lambda_X^A$ of $X_L$, and $\Delta_A$, are
\begin{equation}\label{eq:sc-legs}
\begin{aligned}
\big(\Lambda_U^1,\Lambda_U^2\big)&\simeq\sqrt L\,\big(\cos\tfrac\theta2,\,\sin\tfrac\theta2\big),\\
\big(\Lambda_T^1,\Lambda_T^2\big)&\simeq\sqrt{L-1}\,\big(\sin\tfrac\theta2,\,-\cos\tfrac\theta2\big),\\
\big(\Delta_1,\Delta_2\big)&\simeq\sqrt2\,N\,\big(\cos\tfrac\theta2,\,\sin\tfrac\theta2\big).
\end{aligned}
\end{equation}
Since $\Delta_A$ is proportional to $\Lambda_U^A$, it cancels one of the untwisted legs, and the sum over the nodes is the scalar product of the other two. The reduced structure constants of the main text are therefore $1$ with zero or two twisted operators, and vanish with a single one. With three of them there is nothing to cancel $\Delta_A$, and we find $\mathcal C_{TT\bar T}\simeq-2\cot\theta$.

The corrections keep this form. The powers of $h_A$ cancel between the legs and $\Delta_A$, each twisted operator brings a factor of $(\lambda/\lambda')^{1/4}$, and the angle in~\eqref{eq:sc-legs} is replaced by
\begin{equation}\label{eq:sc-angle}
\theta'-\frac{\mathrm{Cl}_2(2\theta)}{\lambda}\,(4d^2-1),
\end{equation}
with $d=d_X(L)$ for $\Lambda_X$ and $d=1$ for $\Delta_A$, up to corrections of order $\lambda^{-3/2}$. Going from $\theta$ to $\theta'$ rotates all of them by the same angle, so it only changes $\mathcal C_{TT\bar T}$, which becomes $-2\cot\theta'$, and the others have no corrections of order $1/\sqrt\lambda$. For $U_L$ and $\Delta_A$, the term with $4d^2-1$ comes from the one with $1/\alpha$ in $\theta_{W,L}$, because the exponent of $(1+\cos\theta)^{-2\alpha}$ is proportional to $\alpha$. For $T_L$, the term of order $1/\lambda$ comes from the next order of~\eqref{eq:sc-primary-corrections}, which follows from the same matching. The sum over the nodes then reproduces the structure constants of the main text.

\subsection*{$\mathcal{N}=2$ SQCD}

In this section, we elaborate on the strong coupling behavior of
$\mathcal N=2$ SQCD and its possible string theory interpretation.
In particular, we discuss the effective coupling, the observables
associated with the Wilson line and the integrated four-point
function of flavor moment maps.

At strong coupling, the eigenvalue density of SQCD does not spread like a semicircle. Instead, it approaches a fixed profile of width of order one with an exponential tail~\cite{Passerini:2011fe}, which the Gaussian weight cuts at the endpoints $\pm2h$. This is why the effective coupling only grows logarithmically with $\lambda_1$.

\vspace{0.5em}
\noindent\textbf{SQCD as the universal strong node.}
 The logarithmic growth of the effective coupling is a more
general feature of balanced quivers with a hierarchy of
couplings. To see this, consider a node $S$ which is much
more strongly coupled than its neighbors. From the point
of view of node $S$, a bifundamental hypermultiplet connecting
it to node $J$ amounts to $N_J$ fundamental hypermultiplets
whose masses are the eigenvalues of node $J$. By the balance
condition, node $S$ is therefore described by SQCD with
$2N_S$ fundamental hypermultiplets and a distribution of
masses determined by the rest of the quiver.

At strong coupling, a fundamental hypermultiplet of mass $m$
enhances the right tail of the eigenvalue density by a factor
$e^{\pi m/2}$. Averaging over the eigenvalues of node $J$
precisely gives the weighted Wilson loop
\begin{equation*}
\int dx\,\rho_J(x)e^{\pi x/2}
=\langle W_J(\tfrac14)\rangle.
\end{equation*}
Remarkably, the dependence on the entire mass distribution
enters through a single parameter $\kappa$, which can be
absorbed into a rescaling of the coupling. We find
\begin{gather*}
h_S=h_{\rm SQCD}(\kappa\lambda_S),\\
\langle W_S\rangle
=\kappa\,\langle W\rangle_{\rm SQCD}(\kappa\lambda_S),\\
\kappa=\frac1{2N_S}\left[
N_{{\rm f},S}-\sum_{J\neq S}\mathbb C^{SJ}N_J
\langle W_J(\tfrac14)\rangle\right],
\end{gather*}
up to corrections of order $e^{-2\pi h_S}$, or
$\lambda_S^{-2}$ up to logarithms at fixed $\kappa$.
In particular, using the logarithmic dependence of the
effective coupling on $\lambda_1$, we obtain
\begin{equation*}
h_S-h_{\rm SQCD}(\lambda_S)
\simeq\frac{1}{\pi}\log\kappa.
\end{equation*}
Thus, to leading order, the effect of the remaining nodes
is simply to shift the endpoint of the eigenvalue
distribution. In the throat picture discussed in the main
text, this suggests that the local dynamics of the strongly
coupled node is universal, while its embedding into the
quiver determines the length of the throat.

For the $\mathbb Z_2$ quiver with $\lambda_1\gg\lambda_2$,
we have $\kappa=\langle W_2(\tfrac14)\rangle$, which reduces
to $\kappa=1$ in the SQCD limit $\lambda_2\to0$. When
$\lambda_2$ is itself large, this regime overlaps with the
limit $\theta\to\pi$ of the strong coupling expansion of the
$\mathbb Z_2$ quiver. Matching the two expansions fixes the
first subleading corrections in SQCD.

\vspace{0.5em}
\noindent\textbf{SQCD as a limit.} We take the limit $\lambda_1\gg\lambda_2$ of the Wilson loop~\eqref{eq:sc-w} with its corrections~\eqref{eq:sc-wilson}, where $\theta\to\pi$. When we write the loop of node 1 in terms of $\lambda_1$ and $\lambda\equiv(4\pi h_1)^2$, the parameter $\kappa$ cancels, the dependence on $\lambda_2$ drops out, and we find for $\alpha>\frac14$
\begin{equation}\label{eq:sc-sqcd}
\begin{aligned}
\frac{\langle W_1(\alpha)\rangle}{\langle W_{\mathcal N=4}\rangle(\alpha^2\lambda)}&\simeq v(\alpha)\,\frac{\lambda}{\lambda_1}\Big(1+\frac{2-3\log2}{\sqrt\lambda}\Big),\\
v(\alpha)&=\frac{\pi^{3/2}\,\Gamma(2\alpha-\frac12)}{4^\alpha\,\Gamma(\alpha)^2}.
\end{aligned}
\end{equation}
By the universality explained above, this holds for any $\lambda_2\ll\lambda_1$, and in particular for SQCD, where $\lambda_2=0$. At $\alpha=1$ it is~\eqref{eq:sqcd-wilson-ratio}, and with the relation~\eqref{eq:sqcd-coupling} between $\lambda_1$ and $\lambda$ it gives
\begin{equation}\label{eq:sc-sqcd-loop}
\langle W\rangle\simeq\frac{\Gamma(1/4)^2}{32\sqrt{2\pi}}\,e^{\frac{3}{4}\sqrt\lambda}\Big(1+\frac{9}{8\sqrt\lambda}\Big).
\end{equation}

The correlators of chiral primaries follow in the same way. In this limit $\theta_L\to\pi$. For $\lambda_1\to\infty$ at fixed $\lambda_2$, only $\langle T_L\overline T_L\rangle$ grows, so the contribution of $U_L$ to $\mathcal O_L^1$ can be neglected and $\mathcal O_L^1$ becomes the twisted operator, with $\sqrt{\lambda'}=\sqrt\lambda-6\log2$. We thus recover the two-point function~\eqref{eq:sqcd-two-point}, where the term with $\zeta(3)$ comes from the next order of $\langle T_L\overline T_L\rangle$. For the three-point functions only node 1 contributes to~\eqref{eq:chiral-three-point-main}. The legs follow from~\eqref{eq:der-dprop}, and the limit $\alpha\to\infty$ of~\eqref{eq:sc-sqcd} gives $\Delta_1$, with $v(\infty)=\pi/(2\sqrt2)$. Together they give~\eqref{eq:sqcd-CTTT}.

\vspace{0.5em}
\noindent\textbf{Wilson line with masses.}  The same argument gives~\eqref{eq:integrated-wilson-mass} for SQCD.
For masses $\pm m$ the average is $\kappa=\cosh\frac{\pi m}{2}$, which
rescales the coupling $\lambda_1$ and multiplies the Wilson loop by the
same factor, so that $\partial_m^2\log\langle W\rangle\simeq\frac{\pi^2}{4}\big(1+\frac{\partial\log\langle W\rangle}{\partial\log\lambda_1}\big)$. Using $\langle W\rangle\propto\lambda_1^3/\lambda^{3/4}$
with $\sqrt\lambda=4\pi h$, we find
\begin{equation}\label{eq:sqcd-integrated-wilson}
\left.\partial_m^2\log\langle W\rangle\right|_{m=0}
\simeq\pi^2\Big(1-\frac{3}{2\sqrt\lambda}\Big),
\end{equation}
up to relative corrections of order $1/\lambda$. We have checked this
result against the numerical evaluation
of~\eqref{eq:integrated-wilson-mass}. Unlike~\eqref{eq:sqcd-integrated},
it is controlled by the edge of the density, and its corrections are
powers of $1/\sqrt\lambda$.

\vspace{0.5em}
\noindent\textbf{Effective string tension.}
Mitev and Pomoni proposed that a class of observables of
$\mathcal N=2$ superconformal theories can be obtained from
those of $\mathcal N=4$ SYM by a substitution of the
coupling~\cite{Mitev:2014yba}. At strong coupling, such a
substitution would have a natural interpretation as a
renormalization of the string tension.

A sensitive test of this proposal is provided by the
Bremsstrahlung function~\eqref{eq:bremsstrahlung-definition}.
As is known, it requires a different coupling than the Wilson
loop. At weak coupling the difference only starts at order
$\lambda_1^5$~\cite{Mitev:2015oty}, but in SQCD at strong
coupling it is present already at leading
order~\cite{Passerini:2011fe,Fiol:2015mrp}. We find
\begin{equation*}
B\simeq\frac h\pi+\frac{5-12\log2}{8\pi^2}.
\end{equation*}
The Bremsstrahlung function thus agrees with the
$\mathcal N=4$ result at $g=h$ up to the small constant
$(2-3\log2)/(2\pi^2)\simeq-0.004$, whereas the leading
exponential of the Wilson loop requires $g=3h/4$.

The mismatch comes from an overall factor of the Wilson loop,
proportional to $\lambda/\lambda_1\sim e^{-\pi h}$ with
$\lambda=(4\pi h)^2$, which does not depend on the weight
$\alpha$ (cf.~\cite{Fiol:2015mrp}). It cancels in the
Bremsstrahlung function and in ratios of loops with different
weights. For the ratios we find, including the first correction in
$1/\sqrt\lambda$,
\begin{equation}\label{eq:sqcd-ratio}
\frac{\langle W(\alpha)\rangle}{\langle W\rangle}\simeq
\frac{4^{1-\alpha}\,\Gamma(2\alpha-\frac12)}{\Gamma(\frac32)\,\Gamma(\alpha)^2}\,
\frac{\langle W_{\mathcal N=4}\rangle(\alpha^2\lambda)}{\langle W_{\mathcal N=4}\rangle(\lambda)}
\end{equation}
for $\alpha>\frac14$, where the constant in front is between $0.9$
and $1$ for all $\alpha\geq1$. For these combinations, the substitution $g\to h$
thus works to leading and subleading order, up to these constants. It
also works at weak coupling, where
$h^2=g_1^2-12\zeta(3)g_1^6+\dots$ reproduces the first correction
of~\cite{Mitev:2014yba}. For any $\lambda_1$ in between, it gives
$B$ within $2\%$ and the ratios with $\alpha\geq1$ within $10\%$.

\vspace{0.5em}
\noindent\textbf{The mesons stay light.}
In $\mathcal N=4$ SYM, the growth of the string tension at
strong coupling is accompanied by a parametrically large
gap between the supergravity modes and the first massive
string excitations, whose dimensions grow as
$\Delta\sim\lambda^{1/4}$. It is precisely this separation
of scales that allows for a supergravity description of
the low-lying spectrum. Given the logarithmic growth of the
effective string tension observed in SQCD, it is natural
to ask whether a similar separation of scales occurs as
$\lambda\to\infty$.

A particularly convenient way of addressing this question
is provided by the flavor sector of SQCD. The fundamental
hypermultiplets contain scalars $Q$ and $\widetilde Q$
transforming in the fundamental and antifundamental
representations of the gauge group. Contracting their
color indices, we can construct gauge-invariant operators
of the form
\begin{equation*}
\widetilde Q\,\mathcal W\, Q,
\end{equation*}
where $\mathcal W$ is a word of adjoint fields. We refer
to these operators as mesons, in analogy with bound states
of a quark and an antiquark. In a string theory description,
they correspond to open-string states, with the two
fundamental fields at the endpoints of the string.

The lightest mesons are the flavor moment maps,
\begin{equation*}
\mu^a=\widetilde Q_i(T^a)^i{}_j Q^j,
\end{equation*}
where $T^a$ are the generators of the flavor symmetry and
we have displayed one component of the $SU(2)_R$ triplet.
These operators are the superconformal primaries of the
multiplets containing the conserved flavor currents and
their dimensions are protected, $\Delta_\mu=2$. The
dimensions of the unprotected mesons, on the other hand,
can depend nontrivially on the coupling.

To probe their spectrum, we consider the four-point
function of flavor moment maps. In the Veneziano limit,
the leading connected contribution to
$\langle\mu\mu\mu\mu\rangle$, of order $1/N$ for normalized
operators, is given by the color-ordered amplitude $T(U,V)$
of four mesons on a single quark loop, where $U$ and $V$
are the conformal cross ratios. The unprotected mesons
appear in the operator product expansion of two adjacent
moment maps. Their contribution to the four-point function
therefore allows us to test whether they become
parametrically heavy at strong coupling.

Localization gives access to an integrated version of this four-point function through the quartic terms~\eqref{eq:quartic-mass-terms} of $\log Z$ in the masses, as explained in the paragraph on integrated correlators above.
In particular, the single-trace coefficient determines
the integrated color-ordered amplitude,
\begin{align*}
\mathcal I_{\rm SQCD}
&=\frac1\pi\int d^2z\,({\rm Im}\,z)^2\,
\bar D_{1111}(U,V)\,T(U,V)\\
&=2\big(c_{\rm s}-\zeta(3)\big),
\end{align*}
with $U=z\bar z$ and $V=(1-z)(1-\bar z)$. The integral runs over the whole complex plane, and $T$ is normalized as in~\cite{Chester:2026uro}, without the factor $1/k$ of the flavor central charge. It vanishes in the free theory, where $c_{\rm s}=\zeta(3)$.

If the unprotected mesons developed a parametrically large
gap, their exchange would decouple at strong coupling and
the amplitude would reduce to that of the protected
flavor-current multiplet. In the string theory description,
this corresponds to retaining only the massless modes of
the open string. The corresponding supergluon amplitude
\cite{Alday:2021odx} gives
\begin{equation*}
\mathcal I_{\rm gluon}=-2\zeta(3),
\end{equation*}
which cancels the contribution $\zeta(3)$ of free hypermultiplets~\cite{Chester:2026uro}.
A parametrically large gap would therefore require
$c_{\rm s}\to0$ as $\lambda\to\infty$. This is what happens when the eigenvalues spread out at strong coupling: $c_{\rm s}$ is the average over the eigenvalues of a fixed function of width of order one, whose integral vanishes, and for a semicircle of radius $\sqrt\lambda/2\pi$ it is $4\pi^2/(3\lambda)$ up to exponentially small terms~\cite{Behan:2023fqq,Billo:2024ftq}. In SQCD, instead, most eigenvalues stay in a region of fixed width.

Let us now compare this prediction with our localization
result. Turning on masses for the fundamental
hypermultiplets preserves the quadratic dependence of
the planar action on the eigenvalue density. At infinite
coupling, we can therefore determine the free energy
exactly as a function of the mass matrix $\mathbf M$~\cite{Russo:2013kea}. It generates
the integrated correlators of the flavor moment maps and
contains single and double traces of $\mathbf M$. Beyond quadratic
order, its single-trace part is
\begin{equation*}
\log Z_\infty(\mathbf M)\supset
N\sum_{n\geq2}\frac{(-1)^n}{n}
\big[\zeta(2n-1)-\beta(2n)\big]
\operatorname{tr}\mathbf M^{2n},
\end{equation*}
where $\beta(s)=\sum_{k\geq0}(-1)^k(2k+1)^{-s}$ is the
Dirichlet beta function. The zeta values are the contribution
of free hypermultiplets, while the beta values arise from
the exponential tails of the interacting density.

\begin{figure}[h]
\centering
\includegraphics[width=\columnwidth]{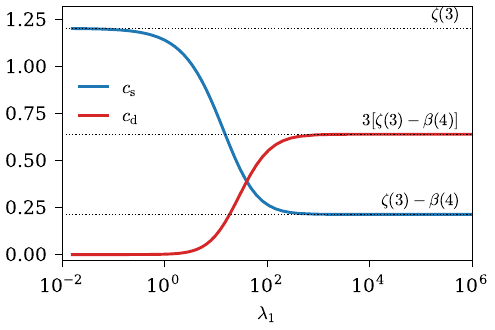}
\caption{Single- and double-trace quartic mass coefficients
$c_{\rm s}$ and $c_{\rm d}$ of the planar SQCD free energy
as functions of the bare 't Hooft coupling $\lambda_1$.}
\label{fig:mass-response}
\end{figure}

In particular, for the quartic terms we find
\begin{align*}
c_{\rm s}&\xrightarrow{\lambda\to\infty}
\zeta(3)-\beta(4),\\
c_{\rm d}&\xrightarrow{\lambda\to\infty}
3\big[\zeta(3)-\beta(4)\big].
\end{align*}
For masses $\pm m$ we have $\partial_m^4\log Z=24N^2(c_{\rm s}+c_{\rm d})$, which gives~\eqref{eq:sqcd-integrated}.
As shown in Fig.~\ref{fig:mass-response}, the single-trace
coefficient decreases monotonically from $\zeta(3)$ at
weak coupling to a finite nonzero value at infinite
coupling, while the double-trace coefficient grows from
zero to three times this value. At weak coupling, both agree with the first terms of the expansions of~\cite{Fiol:2023cml} at equal masses.

We thus find a finite discrepancy with the supergluon
prediction even at infinite coupling,
\begin{align*}
\mathcal I_{\rm SQCD}-\mathcal I_{\rm gluon}
&=2c_{\rm s}\\
&\xrightarrow{\lambda\to\infty}
2\big[\zeta(3)-\beta(4)\big]
\simeq0.43.
\end{align*}
Assuming that $T$ is softer in the Regge limit than the exchange of the flavor current itself, as for an open-string amplitude~\cite{Chester:2026uro}, this discrepancy would
vanish in the limit of an infinite meson gap. We conclude
that unprotected mesons with dimensions of order one
survive at arbitrarily strong coupling.

In the Veneziano limit, however, the word $\mathcal W$ can also contain pairs $Q\widetilde Q$ with contracted flavor indices~\cite{Gadde:2009dj}. These mesons can then be states of two or more light mesons, exchanged through flavor loops, and their dimensions can be of order one even if the massive open strings are heavy. Such loops are suppressed only for $N_{\mathrm f}\ll N$. For example, in long linear quivers at infinite coupling, we find $c_{\rm s}\simeq\big(\frac{\pi^2}{24}-\frac{\pi^4}{384}\big)\frac{N_{\mathrm f}}{N}$ at a node with flavors far from the others, which vanishes only in this limit. The finite value of $c_{\rm s}$ in SQCD, where $N_{\mathrm f}=2N$, therefore shows that some of the mesons $\widetilde Q\,\mathcal W\,Q$ stay light, but not whether they are single open strings or states of several light mesons.

\end{document}